\documentclass[aps,prd,twocolumn,10pt,showkeys,superscriptaddress,nofootinbib,floatfix]{revtex4-2}

\usepackage{amsmath,amssymb}
\usepackage{graphicx}
\usepackage{tikz}
\usepackage{bm}
\usepackage{xcolor}
\usepackage[colorlinks=true,linkcolor=blue!60!black,citecolor=blue!60!black,urlcolor=blue!60!black]{hyperref}

\newcommand{\dd}{\mathrm{d}}
\newcommand{\RR}{\textrm{RR}}
\newcommand{\LR}{\textrm{LR}}

\begin{document}

\title{A Tale of Two Periodicities: Schwinger Effect in Rindler Space}

\author{Suprit Singh}
\email{suprit@iitd.ac.in}
\affiliation{Department of Physics, Indian Institute of Technology Delhi, Hauz Khas, New Delhi 110016, India}

\date{\today}

\begin{abstract}
We investigate Schwinger pair production in a constant electric field as seen by a uniformly accelerated
observer, using worldline instantons together with exact Rindler modes in scalar QED. The instantons form a
one-parameter family labeled by the Killing energy $\omega$ of the produced charge; a horizon winding number
$\mathcal N=\Theta(\omega)$ links the proper-time and Unruh periodicities, and separates pairs nucleated
across the horizon from those nucleated inside the wedge. Along the family, the action splits into an
Unruh--Boltzmann factor and a tunneling factor, and predicts a flat spectrum that ends at the energy
$\omega_*$ of the static instanton. An exact calculation in the Rindler analogue of the Unruh state gives,
remarkably, a Fermi--Dirac spectrum at the Unruh temperature with Fermi level $\omega_*$, even though the
field is bosonic; it reproduces the instanton plateau, prefactor included, and adds a Boltzmann tail above
$\omega_*$. In Schwinger's in-vacuum, on the other hand, past-wedge pairs fill in the Fermi edge and the
spectrum is flat. A laboratory that switches the field on at a finite time excludes these pairs, and its
late-time spectrum is expected to be Fermi--Dirac, as we show at leading semiclassical order. The setting
is thus a flat-space model for pair production near charged horizons and in analogue systems.
\end{abstract}


\maketitle

\section{Introduction}

A strong constant electric field renders the Minkowski vacuum unstable: it decays into charged pairs, an
effect first computed by Schwinger~\cite{Schwinger:1951} and known by his name. For scalar QED the decay rate per unit volume is
\begin{equation}
\frac{\Gamma}{V}=\frac{(eE)^2}{8\pi^3}\sum_{n=1}^{\infty}\frac{(-1)^{n+1}}{n^2}
e^{-n\pi m^2/eE}
\label{eq:Gamma4}
\end{equation}
in $3+1$ dimensions, and
\begin{equation}
\frac{\Gamma}{L}=\frac{eE}{2\pi}\ln\!\left(1+e^{-\pi m^2/eE}\right)
\label{eq:Gamma2}
\end{equation}
in $1+1$ dimensions, with $\hbar=c=1$. Each term of the series comes from a worldline
instanton: a circle of radius $1/\alpha$ in the Euclidean plane, with $\alpha=eE/m$, traversed $n$
times~\cite{Affleck:1982a,Affleck:1982b,Brown:1988,Dunne:2005}. In a static (space-dependent) gauge the
same rate follows from quantum tunneling of each mode through a potential barrier, and Kim and Page related
the single and multiple instantons of that barrier problem to single and multiple pairs~\cite{Kim:2002}.
The same hyperbolic trajectories, continued to Euclidean time, also underlie the Unruh
effect~\cite{Fulling:1973,Davies:1975,Unruh:1976}, and the two phenomena have long been known to be mutually
consistent~\cite{Brout:1991,Parentani:1997,Gabriel:1998,Brout:1995}: charges of different mass but equal
charge are created in thermal equilibrium with one another~\cite{Brout:1991}, and the Unruh process can be
obtained by comparing two neighboring Schwinger processes~\cite{Parentani:1997}.

The Schwinger effect seen by an accelerated observer has been analyzed with Rindler
modes~\cite{Gabriel:2000} and with thermal arguments~\cite{Kim:2017}, part of a wider program of thermal
interpretations of the Schwinger effect in curved backgrounds~\cite{Kim:2016,Cai:2014,Samantray:2019}. The
analogous question for inertial observers was addressed in Ref.~\cite{Garriga:2012}, and with model detectors in
relative motion in Refs.~\cite{Chen:2020,Chen:2023}. Gabriel and
Spindel~\cite{Gabriel:2000} quantized the charged scalar field in $(1+1)$-dimensional Rindler space and
obtained the Bogoliubov coefficients of the Rindler modes. Using Unruh modes built from the inertial
in-modes, they also computed the populations of Rindler out-quanta in the in-vacuum. The same
Rindler-mode problem, for charged particles and open strings as a model of twisted strings in the Milne
orbifold, was analyzed in Refs.~\cite{Berkooz:2003,Berkooz:2004}; there the classical trajectories were
classified by the position of their center relative to the horizon, and the vacuum-persistence amplitude was
split into a Schwinger (volume) and an Unruh (horizon) part, as also in Ref.~\cite{Russo:2009}. With the
gravitational back-reaction of the field included, the problem has been studied for Kaluza--Klein charges in
Melvin-type backgrounds~\cite{Friedmann:2005,Russo:2009}; there the Schwinger and Unruh contributions could
not be disentangled, and pair creation was read as a polarization of the Unruh atmosphere rather than as
tunneling~\cite{Friedmann:2005}. Note that all these works use the in-vacuum or the vacuum-persistence amplitude, and all of
them work with the exact modes.

What has been missing, in our view, is the \emph{semiclassical} counterpart: the instantons that a Rindler
observer would use, how they sit relative to the horizon, and a closer look at the familiar thermal interpretation
of the Schwinger exponent, $\pi m^2/eE=\omega_*/T_U$, that is, a Boltzmann factor at the Unruh
temperature $T_U$~\cite{Brout:1991,Parentani:1997,Kim:2017}. We provide these in this paper. The instantons,
however, do more: they also select the state in which they are to be compared with the exact modes. Their
Euclidean family contains only pairs centered in the observer's wedge; hence they compute the one-way flux of
the Rindler analogue of the Unruh state, thermal on the past horizon and empty at past null infinity, and
not that of the eternal in-vacuum, which in addition contains pairs nucleated in the past wedge. The
Unruh-type state is also the physically relevant one, since a laboratory that switches the field on at a
finite time contains no past-wedge pairs; at late times it measures the flux of this state, at least at
leading semiclassical order. We find that the thermal interpretation is exact for the static instanton,
holds partially for $0<\omega<\omega_*$, and fails for $\omega<0$, where the pairs are nucleated inside the
wedge.

Our main results are as follows:
\begin{enumerate}
\item We construct the instantons in Rindler coordinates in closed form, Eq.~\eqref{eq:w}, and classify
them by their Killing energy $\omega$. A winding number $\mathcal N=\Theta(\omega)$ around the Euclidean
horizon fixes the relation between the two periodicities $2\pi/\alpha$ and $2\pi/\kappa$. It also
determines whether the pair is nucleated across the horizon or inside the wedge (Sec.~\ref{sec:instantons}).
\item Along the family, the invariant action splits into an Unruh--Boltzmann exponent and a tunneling
exponent (Sec.~\ref{sec:action}).
\item The collective coordinates of the instantons map onto Killing energy. This predicts a flat spectrum per unit Rindler time
and energy, which terminates at the energy $\omega_*$ of the static instanton. A uniform treatment of the
barrier smooths this end into a Fermi edge of width $T_U$ (Sec.~\ref{sec:spectrum}).
\item An exact mode calculation in scalar QED gives the Fermi--Dirac spectrum~\eqref{eq:FD} in the
Unruh-type state, in which the past horizon is thermal and past null infinity is empty. It confirms
the instanton prediction, including the prefactor, and shows how it is completed above $\omega_*$
(Sec.~\ref{sec:exact}). In the exact result, the Boltzmann factor and the tunneling factor of item~2 are
the Unruh occupation number and the exact barrier transmission coefficient.
\item Schwinger's in-vacuum, expanded in Rindler modes, has nothing incoming from past null infinity of
the wedge. Its horizon modes carry the Unruh population plus the charges of past-wedge pairs, and its
spectrum is exactly flat, $(2\pi)^{-1}e^{-\pi m^2/eE}$, as found by Gabriel and
Spindel~\cite{Gabriel:2000}. It coincides with the Fermi--Dirac spectrum below
$\omega_*$; above $\omega_*$ the past-wedge pairs fill in the Fermi edge (Sec.~\ref{sec:invac} and
Appendix~\ref{app:invac}).
\end{enumerate}
Several of the exact ingredients are known. The barrier coefficients~\eqref{eq:t2} and~\eqref{eq:r2}, the
in-vacuum horizon populations~\eqref{eq:NH} and the flat spectrum~\eqref{eq:flat} were obtained by Gabriel
and Spindel~\cite{Gabriel:2000}, and the division of charged trajectories in Rindler coordinates at $\omega=0$
and $\omega=\omega_*$ by Berkooz and Pioline~\cite{Berkooz:2003}. New here are the closed-form instanton family
with its winding number and the split of its action, the Unruh-type state and its Fermi--Dirac spectrum, the
identity~\eqref{eq:split2}--\eqref{eq:fraction} that builds this spectrum from the flat in-vacuum flux and
detailed balance at the horizon, the laboratory switch-on argument, and the Einstein form of the horizon
populations (Appendix~\ref{app:invac}).
We also give the $3+1$ dimensional spectrum (Sec.~\ref{sec:3+1}) and discuss static spacetimes and the
difference from a true heat bath (Sec.~\ref{sec:discussion}).

\section{Setup and the inertial frame}\label{sec:setup}

We consider a charged scalar particle in an external field in $(1+1)$ dimensions~\cite{Brown:1988},
\begin{equation}
S=-m\!\int\!\dd\tau\,(-\dot z_a\dot z^a)^{1/2}+e\!\int\!\dd\tau\,\dot z^b A_b ,
\label{eq:action}
\end{equation}
with $F^{ab}=E\,\epsilon^{ab}/\sqrt{-g}$ and $E$ constant. We neglect back-reaction, which is the regime
$e^2\ll eE\ll m^2$. The equation of motion is $a^i=(e/m)F^{ij}u_j$, where $u^a=\dot z^a$ and
$a^i=u^j\nabla_ju^i$.

In inertial coordinates, $\dd s^2=-\dd T^2+\dd X^2$, a charge has constant proper acceleration
$\alpha\equiv eE/m$, and the trajectories with $u^X(0)=0$ are
\begin{equation}
\begin{aligned}
X(\tau)&=X(0)\mp\frac1\alpha\pm\frac1\alpha\cosh\alpha\tau,\\
T(\tau)&=T(0)\pm\frac1\alpha\sinh\alpha\tau .
\end{aligned}
\label{eq:hyperbola}
\end{equation}
These are the two branches of a hyperbola, whose turning points are a distance $2/\alpha$ apart. Under
$\tau\to-i\tau$, $T\to-iT_E$, they join into the instanton, a circle of radius $1/\alpha$; its action
relative to the background is $\pi m^2/eE$. The pair-nucleation probability per unit volume is
$\propto e^{-\pi m^2/eE}$~\cite{Brown:1988}. The two coordinates of the center of the circle, which is also the
center of the Lorentzian hyperbola, are collective coordinates (zero modes); integrating over them gives the
factor of spacetime volume. As we will see in Sec.~\ref{sec:spectrum}, they become Rindler time and Killing energy.

In the inertial frame then, every pair is the same circle, translated: all pairs have the same action,
and nothing distinguishes one position of the center from another. This changes for an accelerated observer, who breaks this
translation symmetry: the observer has a horizon, and a pair can be nucleated on either side of it or across
it. The next section describes the same hyperbolae in the accelerated observer's coordinates, where the position of
the center acquires a physical meaning as the Killing energy of the produced charge.

\section{Rindler frame}\label{sec:rindler}

The frame of a linearly accelerated observer moving towards the right is given by
\begin{equation}
X=\frac{\sqrt{2\kappa\zeta}}{\kappa}\cosh\kappa t,\quad
T=\frac{\sqrt{2\kappa\zeta}}{\kappa}\sinh\kappa t ,
\label{eq:rindlercoords}
\end{equation}
which covers the right Rindler wedge (\RR) with the metric
\begin{equation}
\dd s^2=-2\kappa\zeta\,\dd t^2+\frac{\dd\zeta^2}{2\kappa\zeta},\quad \sqrt{-g}=1 .
\label{eq:rindlermetric}
\end{equation}
A static observer at $\zeta_o$ has acceleration $a_o=\kappa/\sqrt{2\kappa\zeta_o}$. The parameter
$\kappa$ only normalizes the Killing time: $t$ is the proper time at $\zeta=1/2\kappa$. Since
$\sqrt{-g}=1$, $F_{\zeta t}=E$, and we take
\begin{equation}
A=E\,\zeta\,\dd t ,
\label{eq:gauge}
\end{equation}
which vanishes on the horizon, as regularity of the Euclidean section requires. The Killing energy
$\omega$ defined below refers to this gauge. A constant shift $A\to A+c\,\dd t$ leaves the field unchanged
but shifts $\omega$ and $\omega_*$ together by $-ec$, so that differences such as $\omega-\omega_*$, and the
Fermi--Dirac form of Sec.~\ref{sec:exact}, do not depend on it. The value $\omega=0$ does: only in a gauge
that vanishes on the horizon is it the energy of a charge at rest there, and only in such a gauge does the
Euclidean section carry no holonomy around the horizon and $e^{-2\pi\omega/\kappa}$ give the horizon
occupation. The winding threshold $\omega=0$ below is understood in this sense. The equations of motion
are
\begin{equation}
\frac{\dd u^t}{\dd\tau}+\frac1\zeta\,u^tu^\zeta=\frac{\alpha}{2\kappa\zeta}\,u^\zeta,\quad
\frac{\dd u^\zeta}{\dd\tau}+\kappa=2\alpha\kappa\zeta\,u^t .
\label{eq:rindlerEOM}
\end{equation}
The momentum conjugate to $t$, $p_t=m\,u_t+eE\zeta$, is conserved, and the Killing energy
$\omega=-p_t=2\kappa\zeta\,m\,u^t-eE\zeta$ gives
\begin{equation}
u^t=\frac{\omega}{2\kappa m\zeta}+\frac{\alpha}{2\kappa}.
\label{eq:ut}
\end{equation}
The normalization $u_iu^i=-1$ then becomes
\begin{equation}
(u^\zeta)^2=\Big(\frac{\omega}{m}+\alpha\zeta\Big)^2-2\kappa\zeta=\alpha^2(\zeta-\zeta_+)(\zeta-\zeta_-),
\label{eq:energy}
\end{equation}
with
\begin{equation}
\zeta_\pm=\frac{\kappa}{\alpha^2}\Big(1-\frac{\omega}{2\omega_*}\pm q\Big),\quad q\equiv\sqrt{1-\frac{\omega}{\omega_*}},
\label{eq:turning}
\end{equation}
where
\begin{equation}
\omega_*\equiv\frac{\kappa m^2}{2eE}.
\label{eq:omegastar}
\end{equation}
Real turning points require $\omega\le\omega_*$.
The trajectories through the outer turning point are
\begin{align}
\zeta(\tau)&=\frac{\kappa}{\alpha^2}\Big(1-\frac{\omega}{2\omega_*}+q\cosh\alpha\tau\Big),\label{eq:zetaL}\\
\kappa t(\tau)&=\kappa t(0)+\frac{\alpha\tau}{2}+\operatorname{arctanh}\!\Big(\gamma\tanh\frac{\alpha\tau}2\Big),\label{eq:tL}
\end{align}
with $\gamma\equiv(1-q)/(1+q)$.
The partner branch follows from $q\to-q$; these are the hyperbolae~\eqref{eq:hyperbola}, centered at
Minkowski distance $d=q/\alpha$ from the bifurcation point, with
\begin{equation}
\omega=\frac{\kappa\,eE}{2}\Big(\frac1{\alpha^2}-d^2\Big)=\omega_*-eE\,\zeta_c ,
\label{eq:omegad}
\end{equation}
where $\zeta_c=\kappa d^2/2$ is the Rindler position of the center.

\begin{figure}[t]
\centering
\includegraphics[width=0.9\columnwidth]{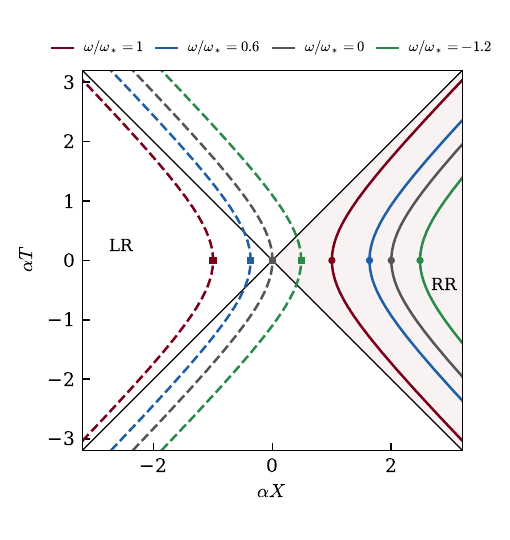}
\caption{Lorentzian pair trajectories in the Minkowski plane, for centers on $T=0$. Solid lines are the
branch through $\zeta_+$, dashed lines the partner. Circles and squares mark the nucleation points of the charge and of its
partner, as in Fig.~\ref{fig:instantons}. The right Rindler
wedge (\RR) is shaded; \LR\ is the left Rindler wedge.
For $0<\omega\le\omega_*$ the partner is nucleated in \LR. For $\omega<0$ both members
are nucleated in \RR, and the partner later crosses the future horizon.}
\label{fig:lorentzian}
\end{figure}

Figure~\ref{fig:lorentzian} shows representative trajectories with centers on $T=0$, together with the
left Rindler wedge (\LR, $X<-|T|$), which is the mirror image of \RR. Each pair consists of the branch
through the outer turning point $\zeta_+$, which carries the charge that accelerates away from the
horizon, and its partner through $\zeta_-$; the turning points are where the pair is nucleated. Which
wedge the partner is nucleated in is set by the sign of $\omega$. For $0<\omega\le\omega_*$ the center
lies inside the circle of radius $1/\alpha$ around the bifurcation point, and the partner is nucleated in
\LR: the pair straddles the horizon at nucleation. In what follows ``horizon-straddling'' always has this
meaning; where the members of a pair end up is a different question, taken up in Sec.~\ref{sec:discussion}. For $\omega<0$ the center lies farther out, and both members are
nucleated in \RR; the partner then falls through the future horizon. At $\omega=0$ the partner's turning
point sits on the bifurcation point.

\begin{figure*}[t]
\centering
\includegraphics[width=0.86\textwidth]{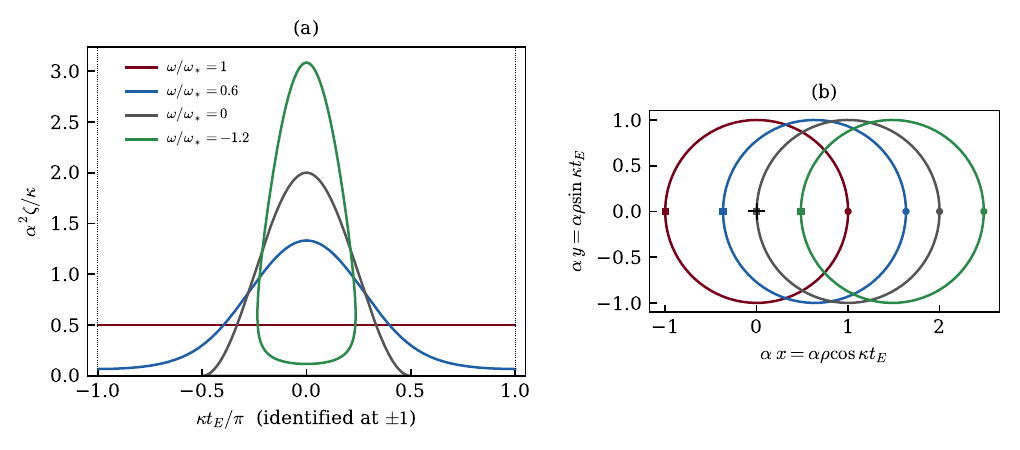}
\caption{Euclidean instantons. (a)~In the $(\kappa t_E,\zeta)$ strip, with
$\kappa t_E=\pm\pi$ identified. (b)~In the Euclidean Rindler plane; the cross marks the horizon.
Circles and squares mark the turning points at $\alpha\tau=0$ and $\pi$. Winding instantons
($\omega>0$) have their turning points at $\kappa t_E=0$ and $\pi$.}
\label{fig:instantons}
\end{figure*}

To summarize, in the Rindler frame the pair trajectories form a one-parameter family, which can be labeled
equivalently by $\omega$, $d$ or $\zeta_c$. The Killing energy is bounded above by $\omega_*$, and its
sign decides whether the pair straddles the horizon. This Lorentzian division, with the thresholds
$\omega=0$ and $\omega=\omega_*$, was also noted by Berkooz and Pioline for charged particles in Rindler
coordinates~\cite{Berkooz:2003}. We now carry them over to the Euclidean sector. Section~\ref{sec:instantons} shows
that this classification has a topological counterpart, a winding number around the horizon, and that
this winding decides how the action is shared between a thermal and a tunneling part (Sec.~\ref{sec:action}).

\section{Instantons and their periodicities}\label{sec:instantons}

We now continue to Euclidean time. With $t\to-it_E$ and $\tau\to-i\tau$, the trajectories become
\begin{align}
\zeta(\tau)&=\frac{\kappa}{\alpha^2}\Big(1-\frac{\omega}{2\omega_*}+q\cos\alpha\tau\Big),\label{eq:zetaE}\\
\kappa t_E(\tau)&=\frac{\alpha\tau}{2}+\arctan\!\Big(\gamma\tan\frac{\alpha\tau}{2}\Big),\label{eq:tE}
\end{align}
where the inverse tangent is continued smoothly through $\alpha\tau=\pi,3\pi,\ldots$, as continuity of
the worldline requires. On its principal branch, the right-hand side of Eq.~\eqref{eq:tE} would jump by
$\pi$, which is not an identification of the Euclidean section and would produce spurious loops. In the
coordinates $\rho=\sqrt{2\kappa\zeta}/\kappa$, $\theta=\kappa t_E$, the Euclidean section is the plane,
$\dd s_E^2=\rho^2\dd\theta^2+\dd\rho^2$. Regularity requires $\theta\sim\theta+2\pi$, i.e.\
$t_E\sim t_E+2\pi/\kappa$, which is the Unruh periodicity. In terms of $w=\rho\,e^{i\theta}$, the
instantons are simply
\begin{equation}
\;w(\tau)=\frac{1}{\alpha}\left(q+e^{i\alpha\tau}\right)\;
\label{eq:w}
\end{equation}
These are circles of radius $1/\alpha$ whose centers lie a distance $d=q/\alpha$ from the Euclidean
horizon (Fig.~\ref{fig:instantons}).

Since $\kappa t_E=\arg(q+e^{i\alpha\tau})$, the instantons have \emph{two periodicities}, tied together by a
winding number:
\begin{align}
\zeta \Big( \tau + \frac{2\pi}{\alpha} \Big) &= \zeta(\tau);\nonumber\\
\quad t_E \Big( \tau + \frac{2\pi}{\alpha} \Big) &= t_E(\tau) + \frac{2\pi}{\kappa} \mathcal{N}\nonumber\\
\text{with}~\mathcal{N}&=\Theta (\omega)
\label{eq:pert}
\end{align}

\begin{itemize}
\item $\omega=\omega_*$: the \emph{static} instanton $\zeta=\kappa/2\alpha^2$,
$\kappa t_E=\alpha\tau$. It is the Euclidean worldline of a charge co-accelerating with the frame, and
sits at the maximum $\omega_*$ of the Killing energy $\omega(\zeta)=m\sqrt{2\kappa\zeta}-eE\zeta$ of a
static charge. With gravitational back-reaction its analogue is the circular Euclidean orbit of
Ref.~\cite{Friedmann:2005}, whose action is likewise of Boltzmann form; here it is one end of a family that
continues to $\omega<0$.
\item $0<\omega<\omega_*$: since $d=q/\alpha<1/\alpha$, the circle encloses the horizon and the loop winds
once around it ($\mathcal N=1$).
\item $\omega=0$: $d=1/\alpha$, and the loop passes through the horizon.
\item $\omega<0$: since $d>1/\alpha$, the circle does not enclose the horizon and the loop does not wind
($\mathcal N=0$). Along it $\theta$ rises and falls back, sweeping at most $2\arcsin(1/q)<\pi$; going
round it $n$ times still gives no winding.
\end{itemize}
Each loop closes after a single proper-time period, and the $n$-fold instantons wind $n\mathcal N$
times. Across half a period, between the two turning points where the instanton joins the Lorentzian
trajectories,
\begin{equation}
\kappa\big[t_E(\pi/\alpha)-t_E(0)\big]=\pi\mathcal N .
\label{eq:half}
\end{equation}
A shift of Rindler time by $i\pi/\kappa$ maps \RR\ to \LR. Winding instantons therefore nucleate one
member in each wedge, while non-winding ones nucleate both in \RR, in agreement with
Fig.~\ref{fig:lorentzian}.

The loops are the same circles as in the inertial frame, only placed differently
relative to the horizon, so they all have the same action. Gabriel and Spindel found the Lorentzian
counterpart of this division: they wrote the Minkowski propagator as a sum over Rindler propagators labeled
by their winding around the horizon, and found that the zero-winding term reproduces the rate obtained from
the Rindler propagator~\cite{Gabriel:2000}. They also noted that for $\omega<0$ the instability of the
vacuum can be read as tunneling between a classical trajectory in \RR\ and its partner when the latter
visits \RR, which is the Lorentzian picture of our non-winding instantons. The next section shows how the
action is shared between a
thermal and a tunneling part, and how the sharing depends on the winding.

\section{Action: Boltzmann factor times tunneling}\label{sec:action}

Analytically continuing $t\to-it_E$, $\tau\to-i\tau$ in the action~\eqref{eq:action} with the
gauge~\eqref{eq:gauge} gives the Euclidean worldline action
\begin{equation}
S_E=\oint L_E\,\dd\tau,\quad
L_E=m\sqrt{g^E_{ij}\dot x^i\dot x^j}-eE\,\zeta\,\dot t_E ,
\label{eq:LE}
\end{equation}
with $g^E_{ij}\dd x^i\dd x^j=2\kappa\zeta\,\dd t_E^2+\dd\zeta^2/2\kappa\zeta$ and a dot denoting $\dd/\dd\tau$.
With $\tau$ the Euclidean proper time the square root is $1$, so the first term is $m$ times the length of
the loop. Each instanton~\eqref{eq:w} is a circle of radius $1/\alpha$, of length $2\pi/\alpha$. In the second
term, $\zeta\,\dd t_E=\tfrac12\rho^2\,\dd\theta$ in the plane coordinates of Sec.~\ref{sec:instantons}, so by
Stokes' theorem
\begin{equation}
\oint\zeta\,\dd t_E=\iint\dd t_E\,\dd\zeta=\iint\rho\,\dd\rho\,\dd\theta=\frac{\pi}{\alpha^2},
\end{equation}
the area of the circle. The area does not depend on where the circle sits relative to the horizon, so for
every $\omega$
\begin{equation}
S_E=\frac{2\pi m}{\alpha}-eE\,\frac{\pi}{\alpha^2}=\frac{\pi m^2}{eE}.
\label{eq:SE}
\end{equation}

The action $S_E$ and the Lagrangian $L_E$ are reparametrization invariant, hence the
worldline Hamiltonian vanishes,
\begin{equation}
H=p_i\dot x^i-L_E=0,\quad p_i\equiv\frac{\partial L_E}{\partial\dot x^i},
\end{equation}
so the action is a phase-space integral,
\begin{equation}
S_E=\oint p_i\,\dd x^i=S_\zeta+S_t,
\label{eq:split}
\end{equation}
with
\begin{equation}
S_\zeta\equiv\oint p_\zeta\,\dd\zeta,\quad S_t\equiv\oint p_{t_E}\,\dd t_E .
\end{equation}

\begin{figure}[t]
\centering
\includegraphics[width=0.9\columnwidth]{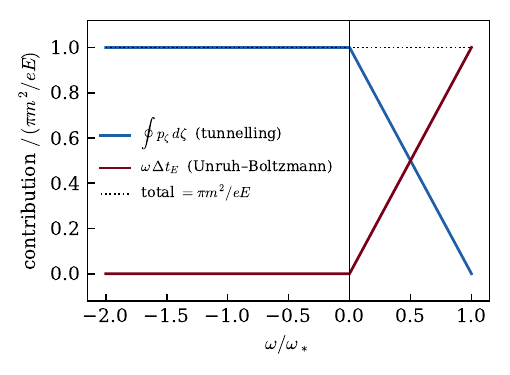}
\caption{The split~\eqref{eq:split} of the instanton action across the family; the total is always
$\pi m^2/eE$.}
\label{fig:action}
\end{figure}

The time component is
$p_{t_E}=2\kappa\zeta\,m\,\dot t_E-eE\zeta$, which is the continuation of $-p_t$ and so equals the Killing energy
$\omega$. Since $t_E$ is cyclic, it is constant along the loop. By Eq.~\eqref{eq:pert}, $t_E$ advances by
$\Delta t_E=2\pi\mathcal N/\kappa$ per circuit, so
\begin{equation}
S_t=\omega\,\Delta t_E=\frac{2\pi\omega}{\kappa}\,\mathcal N=\frac{\pi m^2}{eE}\,\frac{\omega}{\omega_*}\,\mathcal N ,
\label{eq:St}
\end{equation}
using $2\pi\omega_*/\kappa=\pi m^2/eE$. We can compute the radial term directly. Since
$A_\zeta=0$, $p_\zeta=m\dot\zeta/2\kappa\zeta$, and the Euclidean continuation of Eq.~\eqref{eq:energy} is
$\dot\zeta^2=\alpha^2(\zeta_+-\zeta)(\zeta-\zeta_-)$. The loop runs from $\zeta_-$ to $\zeta_+$ and back, so
\begin{equation}
\begin{split}
S_\zeta&=\frac{m\alpha}{\kappa}\int_{\zeta_-}^{\zeta_+}\frac{\sqrt{(\zeta_+-\zeta)(\zeta-\zeta_-)}}{\zeta}\,\dd\zeta\\
&=\frac{\pi m\alpha}{\kappa}\Big(\frac{\zeta_++\zeta_-}{2}-\sqrt{\zeta_+\zeta_-}\Big).
\end{split}
\end{equation}
From Eq.~\eqref{eq:turning}, $\zeta_++\zeta_-=(2\kappa/\alpha^2)(1-\omega/2\omega_*)$ and
$\zeta_+\zeta_-=(\kappa/\alpha^2)^2(\omega/2\omega_*)^2$, so that
\begin{equation}
S_\zeta=\frac{\pi m^2}{eE}\Big(1-\frac{\omega+|\omega|}{2\omega_*}\Big)=\frac{\pi m^2}{eE}\Big(1-\mathcal N\frac{\omega}{\omega_*}\Big).
\label{eq:Szeta}
\end{equation}
The winding number enters through $\sqrt{\zeta_+\zeta_-}=\kappa|\omega|/2\omega_*\alpha^2$. Together, Eqs.~\eqref{eq:St}
and~\eqref{eq:Szeta} reproduce the total~\eqref{eq:SE}.

The term $S_t$ is the exponent of a Boltzmann factor $e^{-\omega/T}$ at the Unruh temperature
$T=\kappa/2\pi$, and $S_\zeta$ is the WKB barrier-penetration exponent. The split runs continuously from pure
thermal activation for the static instanton ($p_\zeta=0$) to pure tunneling for $\omega\le0$
(Fig.~\ref{fig:action}). Section~\ref{sec:exact} shows that
these two factors are (the exponential terms in) the Unruh occupation number of a horizon mode and the
exact transmission coefficient through the Rindler-frame barrier.

It is important to note that the total action is the same for every member of the family; hence the
exponent alone cannot favor one Killing energy over another. The distribution of events in $\omega$ is fixed instead by the
measure over the family, i.e.,\ by the collective coordinates of Sec.~\ref{sec:setup}. This is the subject of
the next section.

\section{Particle number spectrum from instantons}\label{sec:spectrum}

To turn the instanton family into a spectrum, we need the number of pair-creation events in each
element of the family. We obtain it in three steps.

First, the events are counted by the position of their center. In the inertial frame the mean number of
pairs created per unit time and length is
$\Gamma=(eE/2\pi)\,e^{-\pi m^2/eE}$~\cite{Nikishov:1970}; this is the single-instanton term of
Eq.~\eqref{eq:Gamma2}, the leading term of the expansion of the logarithm. It is the mean number of pairs,
and is exact at this order, while the higher terms of Eq.~\eqref{eq:Gamma2} describe vacuum persistence
and do not add to it. The integral over the collective coordinates of Sec.~\ref{sec:setup} then distributes
the events uniformly over the centers, $\dd N=\Gamma\,\dd T_c\,\dd X_c$.

Second, this rate density is a scalar density, so it is the same for every observer. Only the labels
change. In Rindler coordinates the center is at $(t,\zeta_c)$, and since $\sqrt{-g}=1$ in the
coordinates~\eqref{eq:rindlermetric}, $\dd T_c\,\dd X_c=\dd t\,\dd\zeta_c$.

Third, the Euclidean family reaches only centers in \RR. The space of its collective coordinates is the Euclidean Rindler plane,
whose points all have $\zeta_c>0$. Centers in \LR\ or in the future wedge send the positive charge away
from $\mathcal I^+_{\rm R}$ and do not concern the observer. Centers in the past wedge do send it there, but
they are not members of the family; we return to them in Secs.~\ref{sec:invac} and~\ref{sec:switchon}. Together, these give
\begin{equation}
\dd N=\Gamma\,\dd t\,\dd\zeta_c ,\quad \Gamma=\frac{eE}{2\pi}e^{-\pi m^2/eE},\quad \zeta_c>0 .
\label{eq:dN}
\end{equation}
The Rindler observer, however, classifies events by Killing energy. The inertial analogue is familiar: in a
static gauge the barrier seen by a mode of energy $\omega$ is centered at $x_c=-\omega/eE$~\cite{Kim:2002}.
Here Eq.~\eqref{eq:omegad} relates the Killing energy instead to the position of the center relative to
the horizon; it maps $\zeta_c\in(0,\infty)$ onto $\omega\in(-\infty,\omega_*)$
with $|\dd\omega|=eE\,\dd\zeta_c$. This is the relation used in Refs.~\cite{Gabriel:2000,Russo:2009} to
convert a frequency integral into a spacetime volume; here it follows from the zero modes of the
instantons. We thus find that the instantons predict
\begin{equation}
\frac{\dd N}{\dd t\,\dd\omega}\bigg|_{\rm inst}=\frac{\Gamma}{eE}\,\Theta(\omega_*-\omega)
=\frac{1}{2\pi}\,e^{-\pi m^2/eE}\,\Theta(\omega_*-\omega).
\label{eq:instspectrum}
\end{equation}
This spectrum is flat, and it ends at the static instanton. Events with $0<\omega<\omega_*$ are
horizon-straddling ($\mathcal N=1$). Their rate per unit proper time of a static observer with
acceleration $a_o$, using $\dd\tau_o=(\kappa/a_o)\dd t$, is
\begin{equation}
\frac{\dd N_{\rm straddle}}{\dd\tau_o}\bigg|_{\rm inst}=\frac{a_o}{\kappa}\,\frac{\omega_*}{2\pi}e^{-\pi m^2/eE}
=\frac{a_o\,m^2}{4\pi\,eE}\,e^{-\pi m^2/eE}.
\label{eq:straddleinst}
\end{equation}
The spectrum of Eq.~\eqref{eq:instspectrum} thus ends sharply at $\omega_*$: the semiclassical family has
no real Euclidean loops above it, and events there would be invisible to the instanton analysis.

The prefactor $1/2\pi$ in Eq.~\eqref{eq:instspectrum} was taken from the inertial rate; it can also be
derived within the Rindler frame, and this is done in Appendix~\ref{app:prefactor}. The fluctuation
determinant about each loop is the inertial one, because the Euclidean Rindler section is the flat plane
and the instantons are the same circles; the two zero modes of the loop are the collective coordinates
$(t,\zeta_c)$, with unit Jacobian.

\begin{figure*}[t]
\centering
\includegraphics[width=0.9\textwidth]{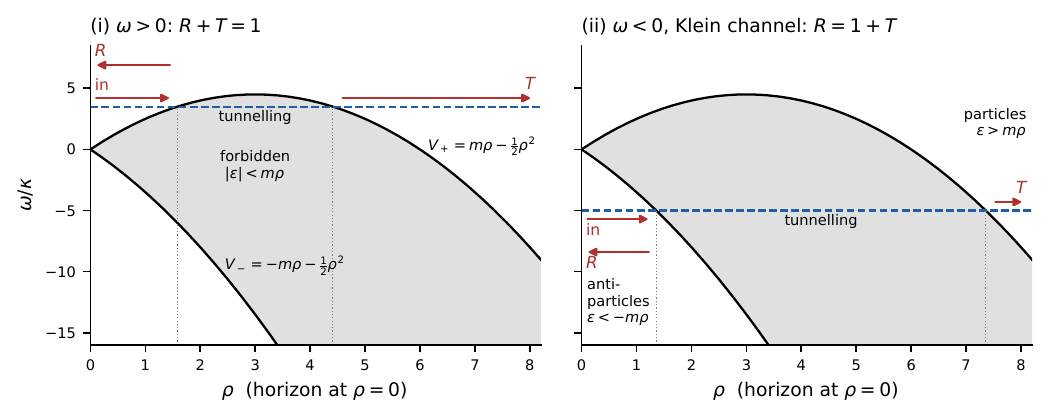}
\caption{The two channels of the radial problem~\eqref{eq:radial}, with $eE=1$ and $m=3$ ($\omega_*/\kappa=4.5$).
The shaded band is the classically forbidden region $|\varepsilon|<m\rho$, bounded by the curves
$V_\pm$ of Eq.~\eqref{eq:Vpm}; a mode of Killing energy $\omega$ is a horizontal line at height $\omega/\kappa$ (dashed), and the
horizon is at $\rho=0$. Dotted verticals mark the classical turning points, and arrows the incident,
reflected ($R=|r_\omega|^2$) and transmitted ($T=|t_\omega|^2$) waves. (i)~$0<\omega<\omega_*$: particles on
both sides of the barrier. (ii)~$\omega<0$, the Klein channel: antiparticles near the horizon, particles far
out.}
\label{fig:channels}
\end{figure*}

We can also compute the prefactor at fixed Killing energy, which is what the spectrum requires. Since
$t$ is cyclic, the problem at fixed $\omega$ reduces to one-dimensional motion in $\zeta$, the barrier
problem of Sec.~\ref{sec:exact} (Fig.~\ref{fig:channels}). There are $\dd\omega/2\pi$ modes per unit
Rindler time, and in each mode the action splits as in Eq.~\eqref{eq:split}: a Boltzmann factor
$e^{-S_t}$ from the horizon, times the barrier penetration $e^{-S_\zeta}$, whose one-dimensional WKB
prefactor is unity; the exact transmission coefficient of Sec.~\ref{sec:exact} confirms this a posteriori. We thus recover the plateau $(2\pi)^{-1}e^{-\pi m^2/eE}$. The edge sits where the
instanton is purely thermal (Sec.~\ref{sec:action}). There the two turning points $\zeta_\pm$ merge,
the barrier is thin, and a treatment that keeps only the leading exponent cannot be trusted at the
scale of the Unruh temperature. The standard remedy is the uniform (parabolic-barrier) approximation,
which replaces $e^{-S_\zeta}$ by Kemble's transmission $1/(1+e^{S_\zeta})$, with
$S_\zeta=2\pi(\omega_*-\omega)/\kappa$ for $0<\omega<\omega_*$ continued analytically to $\omega>\omega_*$,
where it is negative and the turning points are complex. With $S_t=2\pi\omega/\kappa$ this gives
\begin{equation}
\begin{split}
\frac{\dd N}{\dd t\,\dd\omega}\bigg|_{\rm unif}
&=\frac{1}{2\pi}\,\frac{e^{-S_t}}{1+e^{S_\zeta}}\\
&=\frac{1}{2\pi}\,\frac{e^{-\pi m^2/eE}}{1+e^{2\pi(\omega-\omega_*)/\kappa}}\quad(\omega>0).
\end{split}
\label{eq:kemble}
\end{equation}
The uniform semiclassical treatment thus already replaces the sharp edge by a smooth one of width
$T_U=\kappa/2\pi$ and gives a Boltzmann tail above it, since thermal excitation does not stop at the
top of the barrier. For $\omega<0$ the loops do not wind, $S_t=0$ and $S_\zeta=\pi m^2/eE$, and the same
formula gives $(2\pi)^{-1}(1+e^{\pi m^2/eE})^{-1}$: the plateau, up to a relative correction of order
$e^{-\pi m^2/eE}$ to which we return in Sec.~\ref{sec:invac}. To test Eq.~\eqref{eq:kemble} we turn to the
exact mode calculation; it confirms the plateau, and shows that Eq.~\eqref{eq:kemble} is in fact
exact for $\omega>0$.

\section{Exact spectrum from Rindler modes}\label{sec:exact}

\subsection{Radial problem}
We use the radius $\rho=\sqrt{2\kappa\zeta}/\kappa$ and $\lambda\equiv m^2/eE$, so that
$2\pi\omega_*/\kappa=\pi\lambda$. The modes of the charged scalar of Killing energy $\omega$,
$\phi=e^{-i\omega t}R(\rho)$, obey
\begin{equation}
\frac{\dd^2R}{\dd s^2}+\Big[\varepsilon(\rho)^2-m^2\rho^2\Big]R=0,\quad
\varepsilon\equiv\frac{\omega}{\kappa}+\tfrac12 eE\rho^2 ,
\label{eq:radial}
\end{equation}
in the tortoise coordinate $s=\ln\rho$. Here $\varepsilon$ is the kinetic (local) boost energy, with the
sign of the charge chosen so that the quanta are accelerated away from the horizon, as in
Eq.~\eqref{eq:ut}. Near the
horizon ($s\to-\infty$) the solutions are $\rho^{\pm i\omega/\kappa}$. At large $\rho$ they are WKB waves
$e^{\pm i\int\!\sqrt{\varepsilon^2-m^2\rho^2}\,\dd s}$. The classically forbidden region,
$|\varepsilon|<m\rho$, separates the two; its WKB penetration exponent is exactly the first term of
Eq.~\eqref{eq:split}, $2\pi(\omega_*-\omega)/\kappa$ for $0<\omega<\omega_*$ and $\pi\lambda$ for $\omega<0$.

The forbidden region is easiest to see by writing the condition $|\varepsilon|<m\rho$ as a band in the
$(\rho,\omega/\kappa)$ plane,
\begin{equation}
V_-(\rho)<\frac{\omega}{\kappa}<V_+(\rho),\quad V_\pm(\rho)\equiv\pm m\rho-\tfrac12 eE\rho^2 .
\label{eq:Vpm}
\end{equation}
Above $V_+$ the local energy is $\varepsilon>m\rho$ and the wave describes a particle; below $V_-$ it is
$\varepsilon<-m\rho$ and the wave describes an antiparticle. The upper curve $V_+$ is a hump that vanishes
on the horizon and has its maximum $\omega_*/\kappa=\lambda/2$ at $\rho=m/eE$, the radius of the static charge of
Sec.~\ref{sec:instantons}; the lower curve $V_-$ falls monotonically from zero. A mode of Killing energy
$\omega$ is a horizontal line in this plane (Fig.~\ref{fig:channels}), and the sign of $\omega$ decides which
curves the line crosses. There are two channels:
\begin{enumerate}
\item[(i)] $\omega>0$: $\varepsilon>0$ everywhere. The line lies above $V_-$ and crosses only the hump of
$V_+$, so the incident and reflected waves near the horizon and the transmitted wave far out are all
particles. A particle emerging from the horizon is transmitted to infinity with probability $|t_\omega|^2$ or
reflected into $H^+$, and $|r_\omega|^2+|t_\omega|^2=1$.
\item[(ii)] $\omega<0$: $\varepsilon$ changes sign across the barrier, from $\varepsilon<-m\rho$ near the
horizon to $\varepsilon>m\rho$ far out. The line starts below $V_-$, crosses it, traverses the band and
leaves it through the descending side of $V_+$. The waves near the horizon are antiparticles and the
transmitted wave is a particle, with the opposite sign of Klein--Gordon charge, so conservation of the
Klein--Gordon current gives $|r_\omega|^2-|t_\omega|^2=1$ (Appendix~\ref{app:whittaker}). The reflected
antiparticle flux exceeds the incident one, and the excess, $|t_\omega|^2$ per mode, is matched by particles
escaping to $\mathcal I^+_{\rm R}$, each one member of a pair whose antiparticle falls back through $H^+$.
Pairs are thus nucleated \emph{inside} \RR, and $|t_\omega|^2$ is the mean number of pairs per mode. These are ordinary Schwinger pairs, those centered in \RR\ with $\omega<0$, described in
the Rindler frame. In the static gauge~\eqref{eq:gauge} the field is a time-independent potential whose
step mixes the negative- and positive-energy continua, which is the configuration of the Klein
paradox~\cite{Nikishov:1970b,Kim:2002}; we therefore call this the Klein channel.
\end{enumerate}

Note that the band also shows the role of $\omega_*$: a line with $\omega>\omega_*$ passes above the hump and meets no
barrier, so the tunneling exponent vanishes there and only the thermal factor remains.

\begin{figure*}[t]
\centering
\includegraphics[width=0.86\textwidth]{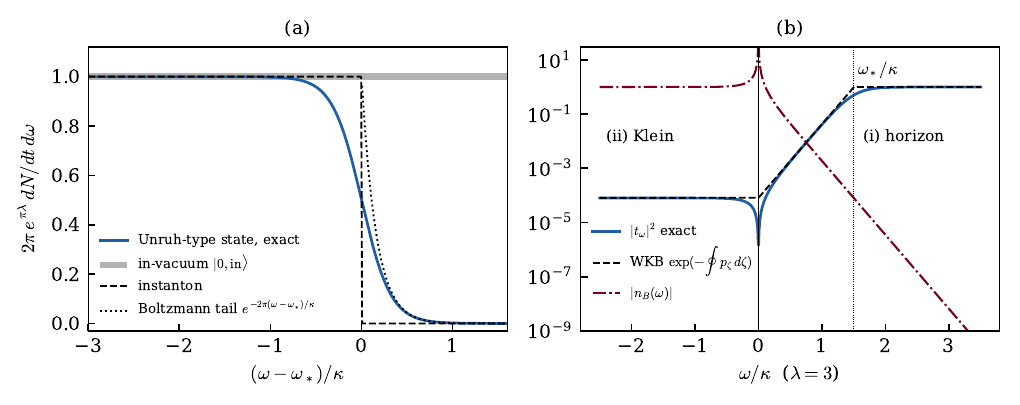}
\caption{(a)~Particle number spectrum in Killing energy, in units of its plateau value $(2\pi)^{-1}e^{-\pi\lambda}$, against
$(\omega-\omega_*)/\kappa$. The parameter $\lambda=m^2/eE$ is a parameter of the problem, not of the state: in both states
it sets the plateau height, and in the Unruh-type state also the position of the edge, $\omega_*=\kappa\lambda/2$. In these scaled variables the exact results no longer depend on $\lambda$. Solid line: the exact
Fermi--Dirac result~\eqref{eq:FD} in the Unruh-type state. Dashed: the instanton prediction~\eqref{eq:instspectrum}. Dotted: Boltzmann tail. Grey band: the exact spectrum~\eqref{eq:flat} in Schwinger's in-vacuum, flat at the plateau value for all $\omega$. (b)~Exact transmission~\eqref{eq:t2} compared with its WKB form $\exp(-\oint p_\zeta\,\dd\zeta)$, and the Bose factor $|n_B|$, for $\lambda=3$ such that the Fermi edge lies at $\omega/\kappa = 1.5$.  Above $\omega_*$ there are no real turning points, and the WKB exponent is set to zero. Their product is the spectrum in (a).}
\label{fig:spectrum}
\end{figure*}

\subsection{Exact transmission}
Equation~\eqref{eq:radial} is a Whittaker equation in $z=ieE\rho^2/2$. Imposing a purely outgoing wave at infinity and using the
Whittaker connection formulae (Appendix~\ref{app:whittaker}) gives, for both channels, the transmission coefficient, 
\begin{equation}
|t_\omega|^2=\frac{e^{-\pi\lambda/2}\,\sinh(\pi|\omega|/\kappa)}{\cosh\big(\pi(\omega-\omega_*)/\kappa\big)} ,
\label{eq:t2}
\end{equation}
and the reflection coefficient
\begin{equation}
|r_\omega|^2=\frac{e^{-\pi\omega/\kappa}\,\cosh(\pi\lambda/2)}{\cosh\big(\pi(\omega-\omega_*)/\kappa\big)} ,
\label{eq:r2}
\end{equation}
with $|r_\omega|^2+|t_\omega|^2=1$ in channel (i) and $|r_\omega|^2-|t_\omega|^2=1$ in channel (ii). The
transmission coincides with the Rindler-mode Bogoliubov coefficient of Gabriel and Spindel~\cite{Gabriel:2000}
(see Ref.~\cite{Berkooz:2003} for the absolute value), and the same transmission governs winding-string
production in Misner space~\cite{Berkooz:2004}. These works considered the in-vacuum, whose Rindler
populations Gabriel and Spindel noted are not equilibrium distributions; the Unruh-type state, in which it
is used below, was not considered there.
For $|\omega|\gg\kappa$ and
$\omega<\omega_*$, $|t_\omega|^2\simeq e^{-2\pi(\omega_*-\omega\Theta(\omega))/\kappa}$, which is the tunneling factor of
Eq.~\eqref{eq:split} shown in Fig.~\ref{fig:spectrum}(b).

The exact coefficients also have a simple factorized form. With the two barrier actions
\begin{equation}
S_{\rm w}=\frac{\pi m^2}{eE}\Big(1-\frac{\omega}{\omega_*}\Big),\quad
S_{\rm nw}=\frac{\pi m^2}{eE},
\label{eq:Swnw}
\end{equation}
which differ by $S_{\rm nw}-S_{\rm w}=2\pi\omega/\kappa$, the transmission~\eqref{eq:t2} and the reflection~\eqref{eq:r2} read, for both signs of $\omega$,
\begin{equation}
|r_\omega|^2=\frac{1+e^{-S_{\rm nw}}}{1+e^{-S_{\rm w}}},\quad
|t_\omega|^2=\frac{|1-e^{-2\pi\omega/\kappa}|}{1+e^{S_{\rm w}}} ,
\label{eq:rtfactor}
\end{equation}
Two kinds of factor appear. The \emph{barrier factors} $1+e^{\pm S}$ have the form of Kemble's
transmission through a parabolic barrier of action $S$, and $S_{\rm w}$ is the radial action $S_\zeta$ of
the winding instantons, Eq.~\eqref{eq:Szeta} with $\mathcal N=1$, continued to all $\omega$. The
\emph{horizon factor} $|1-e^{-2\pi\omega/\kappa}|$ depends on $\omega$ alone; it is $1/(1+n_B)$ for
$\omega>0$ and $1/n_B$ for $\omega<0$, so that with the Bose factors of Sec.~\ref{sec:unruhstate} it gives
the Boltzmann factor $e^{-2\pi\omega/\kappa}$, and the flux in the Unruh-type state is
$e^{-2\pi\omega/\kappa}/(1+e^{S_{\rm w}})$ for both signs of $\omega$. Appendix~\ref{app:whittaker}
shows that $S_{\rm w}$ and $S_{\rm nw}$ are the two values of the WKB integral across the barrier, which
differ by one circuit of the horizon, and so by the thermal action $S_t$.

\subsection{The Unruh-type state and the Fermi--Dirac spectrum}\label{sec:unruhstate}
It helps to consider first the field-free case. For $E=0$, Eq.~\eqref{eq:radial} reads
$\dd^2R/\dd s^2+(\omega^2/\kappa^2-m^2e^{2s})R=0$: the effective potential $m^2\rho^2=m^2e^{2s}$ grows without bound, and
the only solution that does not blow up at large $\rho$ is the modified Bessel function $K_{i\omega/\kappa}(m\rho)$,
which decays as $e^{-m\rho}$. Every mode is therefore totally reflected. A wave emerging from the past
horizon $H^-$ is turned back by the mass barrier and leaves through the future horizon $H^+$, with
$|r_\omega|=1$ and $t_\omega=0$, and no mode reaches $\mathcal I^\pm_{\rm R}$. This is the wave version of a
familiar classical fact: a free massive particle crosses \RR\ along an inertial straight line, which enters
through $H^-$ and leaves through $H^+$; only light rays reach null infinity. The modes emerging from $H^-$,
one for each $\omega$ and each sign of the charge, then form a complete set on \RR, and a state on \RR\ is
fixed by its data on $H^-$ alone. The Minkowski vacuum is the vacuum with respect to the affine parameter
$U$ along $H^-$, and in Killing energy this gives the Unruh populations $n_B(\omega)=(e^{2\pi\omega/\kappa}-1)^{-1}$ in
every mode~\cite{Unruh:1976,Bisognano:1976}; we derive this in Appendix~\ref{app:unruh}. Since the reflection is total, the reflected waves carry the
same thermal populations into $H^+$: the bath is in equilibrium, and a static observer sees no net flux.

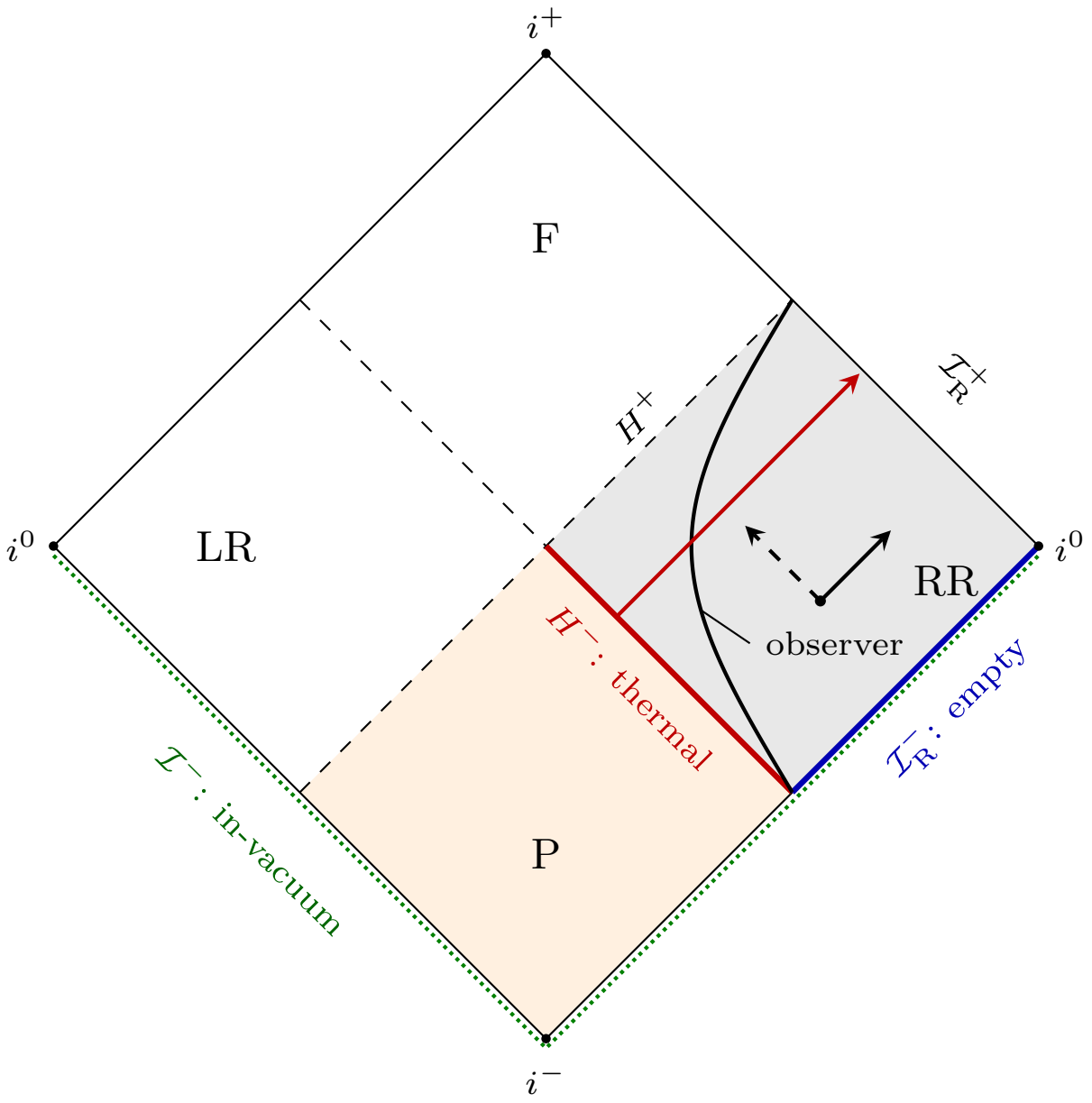
\begin{figure}[t]
\centering
\begin{tikzpicture}[scale=1.15,>=stealth]
  \def\h{1.5707963}
  \fill[gray!18] (0,0) -- ({\h},{\h}) -- ({2*\h},0) -- ({\h},{-\h}) -- cycle;
  \fill[orange!12] (0,0) -- ({\h},{-\h}) -- (0,{-2*\h}) -- ({-\h},{-\h}) -- cycle;
  \draw[thin] ({-2*\h},0) -- (0,{2*\h}) -- ({2*\h},0) -- (0,{-2*\h}) -- cycle;
  \draw[thin,dashed] ({-\h},{-\h}) -- ({\h},{\h});
  \draw[thin,dashed] ({-\h},{\h}) -- ({\h},{-\h});
  \draw[very thick,red!75!black] (0,0) -- ({\h},{-\h});
  \draw[very thick,blue!70!black] ({\h},{-\h}) -- ({2*\h},0);
  \draw[thick,green!50!black,densely dotted] ({-2*\h},-0.06) -- (0,{-2*\h-0.06}) -- ({2*\h},-0.06);
  \draw[thick,domain=-9:9,samples=241,smooth,variable=\x]
    plot ({rad(atan(0.5*exp(\x)))+rad(atan(0.5*exp(-\x)))},
          {rad(atan(0.5*exp(\x)))-rad(atan(0.5*exp(-\x)))});
  \draw[->,thick,red!75!black] (0.45,-0.45) -- (2.00,1.10);
  \fill (1.75,-0.35) circle (0.035);
  \draw[->,thick] (1.75,-0.35) -- (2.20,0.10);
  \draw[->,thick,dashed] (1.75,-0.35) -- (1.27,0.13);
  \fill (0,{2*\h}) circle (0.03); \fill (0,{-2*\h}) circle (0.03);
  \fill ({2*\h},0) circle (0.03); \fill ({-2*\h},0) circle (0.03);
  \node[above] at (0,{2*\h}) {\scriptsize $i^+$};
  \node[below] at (0,{-2*\h-0.06}) {\scriptsize $i^-$};
  \node[right] at ({2*\h},0) {\scriptsize $i^0$};
  \node[left] at ({-2*\h},0) {\scriptsize $i^0$};
  \node at (2.55,-0.22) {\small RR};
  \node at ({-1.3*\h},0) {\small LR};
  \node at (0,{1.25*\h}) {\small F};
  \node at (0,{-1.25*\h}) {\small P};
  \node[red!75!black,rotate=-45] at (0.55,-0.88) {\scriptsize $H^-$: thermal};
  \node[blue!70!black,rotate=45] at (2.62,-1.02) {\scriptsize $\mathcal I^-_{\rm R}$: empty};
  \node[rotate=-45] at (2.66,1.08) {\scriptsize $\mathcal I^+_{\rm R}$};
  \node[rotate=45] at (0.58,0.84) {\scriptsize $H^+$};
  \node[green!40!black,rotate=-45] at (-1.86,-1.86) {\scriptsize $\mathcal I^-$: in-vacuum};
  \node[anchor=west] (obs) at (1.30,-0.62) {\scriptsize observer};
  \draw[thin] (obs.west) -- (0.99,-0.41);
\end{tikzpicture}
\caption{Penrose diagram of Minkowski space. The right Rindler wedge (RR) is shaded, and the past wedge
(P) is tinted. The Unruh-type state of \RR\ is specified on two surfaces: the past horizon $H^-$ (red),
where it is the vacuum with respect to the affine parameter $U$ and so thermal in Rindler frequency, and
past null infinity $\mathcal I^-_{\rm R}$ (blue), where it is empty. Schwinger's in-vacuum is specified
instead on $\mathcal I^-$ (dotted; see Sec.~\ref{sec:invac}). The black curve is a static observer. The red
arrow is a horizon quantum transmitted to $\mathcal I^+_{\rm R}$ [channel (i)]; the dot is a pair
nucleated inside \RR, whose particle escapes and whose antiparticle (dashed) falls through $H^+$
[the Klein channel (ii)]. Pairs centered in P also send charges to $\mathcal I^+_{\rm R}$; they are present in the
in-vacuum but not in the Unruh-type state (Sec.~\ref{sec:switchon}).}
\label{fig:penrose}
\end{figure}

The electric field changes this picture completely. The potential is replaced by the band of Eq.~\eqref{eq:Vpm}, whose upper
edge $V_+$ is a hump of finite height $\omega_*/\kappa$ rather than a wall, so the barrier becomes transmitting. Modes from $H^-$ now reach future null infinity $\mathcal I^+_{\rm R}$, and modes
from past null infinity $\mathcal I^-_{\rm R}$ fall into $H^+$. A state on \RR\ must therefore be specified on
two surfaces, $H^-=\{V=0,\,U<0\}$ and $\mathcal I^-_{\rm R}=\{U\to-\infty,\,V>0\}$ (Fig.~\ref{fig:penrose}).
Table~\ref{tab:states} lists four natural choices.

\begin{table}[t]
\caption{States of the charged field on \RR, specified by their data on the past horizon $H^-$ and on past
null infinity $\mathcal I^-_{\rm R}$. All four are invariant under boosts.}
\label{tab:states}
\begin{ruledtabular}
\begin{tabular}{llll}
State & $H^-$ & $\mathcal I^-_{\rm R}$ & Character\\
\hline
Rindler (Boulware) & empty & empty & singular on $H^\pm$\\
Unruh-type & $n_B$ & empty & flux~\eqref{eq:FD}\\
Hartle--Hawking-type & $n_B$ & $n_B$ & KMS under boosts\\
Schwinger in-vacuum & Eq.~\eqref{eq:NH} & empty & flux~\eqref{eq:flat}
\end{tabular}
\end{ruledtabular}
\end{table}

We first evaluate the flux in the \emph{Unruh-type state}. On $H^-$ it is the vacuum with respect to the
affine parameter $U$, so the Rindler modes emerging from the horizon are populated thermally at the Unruh
temperature~\cite{Unruh:1976}. Since the gauge~\eqref{eq:gauge} vanishes on the horizon, the field there is
free and this condition is unambiguous. On $\mathcal I^-_{\rm R}$ it is empty; this is the Rindler analogue
of the Unruh state of an eternal black hole~\cite{Unruh:1976}, which is the vacuum in Kruskal $U$ on $H^-$ and
in advanced time $v$ on $\mathcal I^-$. Its analogue for a black hole formed by collapse is not
Schwinger's in-vacuum but a field switched on at a finite time, which we treat at leading semiclassical
order in Sec.~\ref{sec:switchon}. Like the Unruh
state, the Unruh-type state is stationary but not in equilibrium: it carries a
steady outgoing flux, because $H^-$ and $\mathcal I^-_{\rm R}$ are populated at different temperatures. The
state that is KMS under boosts, thermal on both surfaces, is the Hartle--Hawking-type state of
Table~\ref{tab:states}. It is also the state that the Euclidean section defines, since a path integral on
the plane with $t_E\sim t_E+2\pi/\kappa$ is a thermal trace over boosts. The instanton, however, enters
through the imaginary part of the free energy. In Affleck's thermal metastability
formula~\cite{Affleck:1981}, the decay rate of a metastable thermal state is given by the imaginary part
of its free energy, and this counts only the thermal flux incident on the barrier from the metastable
side, here the horizon; nothing incident from the far side enters. That one-way flux is the entire
outgoing flux of the Unruh-type state, in which $\mathcal I^-_{\rm R}$ is empty, and this is why the
instanton results are to be compared with the Unruh-type state. Its temperature is with respect to boosts,
i.e.\ Rindler time; Minkowski time is not made periodic (Sec.~\ref{sec:discussion}). At $E=0$ it is the
Minkowski vacuum. Schwinger's in-vacuum agrees with it on $\mathcal I^-_{\rm R}$ but not on $H^-$;
that difference is worked out in Sec.~\ref{sec:invac}. The outgoing number of quanta per mode at large $\rho$ is then
the following.
\begin{itemize}
\item In channel (i), $n_B(\omega)\,|t_\omega|^2$.
\item In channel (ii), Bose enhancement by the thermal antiparticles incident from the horizon gives
$|t_\omega|^2\big(1+n_B(|\omega|)\big)=|t_\omega|^2/(1-e^{2\pi\omega/\kappa})$.
\end{itemize}
In channel (ii) the outgoing particle operator contains the \emph{creation} operator of the incident
antiparticle, $a_{\rm out}=t_\omega\,b^\dagger_{H^-}+r'_\omega\,a_{\mathcal I^-}$, in the field expansion
$\phi=\sum(a\,f+b^\dagger f^*)$ of Appendix~\ref{app:unruh}. This is because $\varepsilon$, and with it the
sign of the Klein--Gordon norm, changes across the barrier (Appendix~\ref{app:whittaker}). Here $r'_\omega$
is the reflection amplitude of a wave incident from $\mathcal I^-_{\rm R}$, with $|r'_\omega|=|r_\omega|$, and
it multiplies an empty population. The expectation value, $\langle a^\dagger_{\rm out}\,a_{\rm out}\rangle = \langle b\,b^\dagger\rangle |t_\omega|^2$, and $\langle b\,b^\dagger\rangle=1+n_B$: the unity factor is spontaneous
pair creation, the $|t_\omega|^2$ Schwinger pairs per mode that are present even with nothing incident, and
$n_B$ is emission stimulated by the thermal antiparticles. In channel (i) no creation operator appears, \(\langle a_{\text{out}}^\dagger a_{\text{out}} \rangle = \vert{}t_\omega\vert{}^2 \langle a^\dagger a \rangle = \vert{}t_\omega\vert{}^2 n_B\), and
the flux has no spontaneous term.
We can combine both channels into a single closed form,
$|t_\omega|^2/|e^{2\pi\omega/\kappa}-1|=(e^{\pi\lambda}+e^{2\pi\omega/\kappa})^{-1}$. With $\dd\omega/2\pi$ modes per
unit Rindler time,
\begin{equation}
\;\frac{\dd N}{\dd t\,\dd\omega}=\frac{1}{2\pi}\,
\frac{e^{-\pi m^2/eE}}{1+e^{(\omega-\omega_*)/T_U}}~\text{for all }\omega,~ T_U=\frac{\kappa}{2\pi}\;
\label{eq:FD}
\end{equation}
Remarkably, this is a Fermi--Dirac distribution in Killing energy, at the Unruh temperature, with the
static instanton energy $\omega_*$ as the Fermi level, even though the field is bosonic. We call the region of width $T_U$
around $\omega_*$, where the spectrum falls from its plateau value, the Fermi edge. The Fermi--Dirac form is not a statement about
quantum statistics, nor is it the apparent inversion of statistics that Takagi found for detectors in odd
spacetime dimensions~\cite{Takagi:1986}: the Bose factor $|n_B|$ and the transmission $|t_\omega|^2$ each have a pole or zero at
$\omega=0$, and these cancel in the product. Its physical origin is given by Eq.~\eqref{eq:fraction} of
Sec.~\ref{sec:invac}, and the way it appears in the mode functions in Appendix~\ref{app:whittaker}. For
$\omega>0$ it coincides with the uniform semiclassical result~\eqref{eq:kemble}; its structure is as follows:
\begin{itemize}
\item For $\omega_*-\omega\gg T_U$ the spectrum is flat and equals the instanton
prediction~\eqref{eq:instspectrum}, \emph{including the prefactor} $1/2\pi$. For $0<\omega<\omega_*$ it
is the product of the two factors in Eq.~\eqref{eq:split}: the Unruh occupation
$\simeq e^{-2\pi\omega/\kappa}$ times the transmission $\simeq e^{-\pi\lambda+2\pi\omega/\kappa}$. For
$\omega<0$ it is pair creation inside the wedge (the Klein channel), with the Minkowski value
$e^{-\pi\lambda}$.
\item Near $\omega_*$ the instanton step is smoothed over a width $T_U$. The two expressions
coincide to exponential accuracy away from $\omega_*$ [Fig.~\ref{fig:spectrum}(a)].
\item For $\omega-\omega_*\gg T_U$ the spectrum is the Boltzmann tail $e^{-\omega/T_U}$.
Quanta emerging from the past horizon pass \emph{over} the barrier classically, $|t_\omega|^2\to1$. This is thermal activation, and
the static instanton plays the role of a worldline sphaleron, as in the thermal Schwinger
problem~\cite{Gould:2018}. No real Euclidean loop exists here: for $\omega>\omega_*$, $q$ is imaginary and the
would-be center has $\zeta_c<0$ in Eq.~\eqref{eq:omegad}, off the Euclidean Rindler section, in the past
wedge (Sec.~\ref{sec:switchon}). The Boltzmann tail is activation over the barrier, not tunneling. The continued $S_\zeta=2\pi(\omega_*-\omega)/\kappa$ is
negative, the barrier factor $1/(1+e^{S_\zeta})$ of Eq.~\eqref{eq:kemble} tends to one, and the flux is the
Boltzmann factor $e^{-S_t}$ with $S_t=2\pi\omega/\kappa$. Continuing the leading exponent
$e^{-S_t-S_\zeta}=e^{-\pi m^2/eE}$ instead would give the flat plateau, which is the in-vacuum result of
Sec.~\ref{sec:invac}, not that of the Unruh-type state.
\end{itemize}

\subsection{Horizon-straddling rate}
Integrating Eq.~\eqref{eq:FD} over $\omega>0$, we obtain the exact rate of quanta whose partners lie behind
the horizon. Per unit proper time of a static observer with acceleration $a_o$,
\begin{equation}
\frac{\dd N_{\rm straddle}}{\dd\tau_o}=\frac{a_o}{4\pi^2}\,e^{-\pi m^2/eE}\,
\ln\!\left(1+e^{\pi m^2/eE}\right).
\label{eq:straddle}
\end{equation}
For $m^2\gg eE$ this reduces to the instanton result~\eqref{eq:straddleinst}. This rate is directly
observable for the accelerated observer: it is the flux of positive-Killing-energy charged quanta
reaching large $\zeta$, and it depends on the observer only through the factor $a_o$. The $\omega<0$
quanta also reach $\mathcal I^+_{\rm R}$, since $\varepsilon\to+\infty$ at large $\rho$ for either sign of
$\omega$. They are nucleated throughout \RR, however, with $\omega/\kappa\simeq-\tfrac12eE\rho^2$ for nucleation at radius
$\rho$, so their total rate per unit Rindler time diverges and only their density~\eqref{eq:FD} is
meaningful.

\subsection{Schwinger's in-vacuum}\label{sec:invac}
The physical state of an eternal constant field is Schwinger's in-vacuum $|0,\mathrm{in}\rangle$, which
has no quanta at inertial $T\to-\infty$. Although the field is massive, its asymptotic past is past null
infinity $\mathcal I^-$ rather than past timelike infinity $i^-$. Every charged trajectory in a constant field
is a hyperbola that approaches the light cone, so a positive charge arrives from the right half of
$\mathcal I^-$ along $V=\mathrm{const}$ and a negative charge from the left half along $U=\mathrm{const}$
(dotted in Fig.~\ref{fig:penrose}). The
in-modes are accordingly labeled by a light-cone momentum. Without the field, or before a finite
switch-on, the asymptotic past of a massive quantum would instead be $i^-$. In Appendix~\ref{app:invac} we expand it in Rindler modes of
\RR. In the light-cone gauge $eA=-\tfrac12eE\,U\dd V$, with $U=T-X$ and $V=T+X$,
the positive-frequency in-modes are exactly the solutions that are analytic and bounded in the lower half
of the complex $U$ plane. The negative-frequency in-modes follow from them by $X\rightarrow -X$ and complex conjugation. Projecting the Rindler
modes onto these two families gives three results.
\begin{itemize}
\item \textbf{Past null infinity of \RR\ is empty and uncorrelated.} The annihilation operator of every
Rindler mode incoming from $\mathcal I^-_{\rm R}$ annihilates $|0,\mathrm{in}\rangle$. That part of the
state used above is therefore exact.
\item \textbf{The horizon population is not purely thermal.} With $n_B=(e^{2\pi|\omega|/\kappa}-1)^{-1}$,
\begin{align}
N_{H^-}(\omega)&=n_B+e^{-\pi\lambda}\big(1+n_B\big)&&(\omega>0),\nonumber\\
\bar N_{H^-}(\omega)&=\big(1+e^{-\pi\lambda}\big)\,n_B&&(\omega<0),
\label{eq:NH}
\end{align}
for particles and antiparticles respectively. The terms proportional to $e^{-\pi\lambda}$ are the charges
of Schwinger pairs nucleated in the past wedge, which cross $H^-$ into \RR, with Bose enhancement by the
thermal population. In the projection of Appendix~\ref{app:invac} the two terms come from in-modes of
opposite light-cone momentum $k$: those with $k>0$ reduce on $H^-$ to the plane waves of the field-free
case and give $n_B$, while those with $k<0$, whose hyperbolae are centered in the past wedge, carry the
factor $e^{-\pi\lambda}$.
\item \textbf{The outgoing flux is the same in every mode}:
\begin{equation}
\frac{\dd N}{\dd t\,\dd\omega}\bigg|_{\rm in}=\frac{1}{2\pi}\,e^{-\pi m^2/eE}\quad
\text{for all }\omega.
\label{eq:flat}
\end{equation}
\end{itemize}
The quanta that fall back through $H^+$ have mean numbers $(1+e^{-\pi\lambda})\,n_B$ for particles
($\omega>0$) and $n_B+e^{-\pi\lambda}(1+n_B)$ for antiparticles ($\omega<0$). Equation~\eqref{eq:flat} and these
two populations were first obtained by Gabriel and Spindel, Eqs.~(6.32)--(6.34) of
Ref.~\cite{Gabriel:2000}; they wrote $|0,\mathrm{in}\rangle$ in terms of Unruh modes built from the
inertial in-modes and read off the occupation of each Rindler out-mode. Our derivation projects the
in-modes directly onto the Rindler modes on the past horizon and at null infinity. It also gives the in-vacuum content
of the \emph{incoming} Rindler modes, namely Eq.~\eqref{eq:NH} and the vacuum at past null infinity. This
is what connects the in-vacuum to the Unruh-type state used above, and to the instantons.

The two spectra are, in fact, related by an exact identity,
\begin{equation}
e^{-\pi\lambda}=\frac{e^{-\pi\lambda}}{1+e^{2\pi(\omega-\omega_*)/\kappa}}+\frac{e^{-\pi\lambda}}{1+e^{-2\pi(\omega-\omega_*)/\kappa}} .
\label{eq:split2}
\end{equation}
The first term is the Fermi--Dirac spectrum~\eqref{eq:FD}, i.e.\ $|t_\omega|^2n_B$: thermal quanta from the past horizon
transmitted to infinity. The second term is $|t_\omega|^2e^{-\pi\lambda}(1+n_B)$, the transmitted past-wedge
pairs. Below $\omega_*$ the second term is smaller by $e^{-2\pi(\omega_*-\omega)/\kappa}$, so in the
in-vacuum too the instanton prediction~\eqref{eq:instspectrum} holds there. Above
$\omega_*$ the past-wedge pairs fill in the Fermi edge, and the Boltzmann tail of the Unruh-type state is
replaced by the flat Schwinger value. The Fermi edge is therefore a property of the Unruh-type state, and not of $|0,\mathrm{in}\rangle$. In the
in-vacuum the Unruh population is still present: it is visible in the horizon modes~\eqref{eq:NH} and in
the quanta that fall back through $H^+$. In the transmitted flux it is completed by the past-wedge
pairs, so that the accelerated observer measures, in Killing energy, the flat flux of the inertial
Schwinger process. The vacuum-persistence amplitude has been split differently before, into a Schwinger term
proportional to the volume and an Unruh term from the horizon~\cite{Berkooz:2003,Russo:2009}.
Equation~\eqref{eq:split2} instead splits the transmitted flux mode by mode, into the bath's share and the
past-wedge pairs, and it is this split that isolates the Fermi edge.

The identity~\eqref{eq:split2} also explains where the Fermi--Dirac form comes from by reading
Eqs.~\eqref{eq:NH} and~\eqref{eq:flat} together. For $\omega>0$ the in-vacuum carries two populations on
$H^-$: the Unruh bath $n_B$, and the charges of past-wedge pairs, whose bare number $e^{-\pi\lambda}$ is
enhanced by the bath to $e^{-\pi\lambda}(1+n_B)$. Both cross the same barrier with the same $|t_\omega|^2$,
so the fraction of the transmitted flux that comes from the bath is
\begin{equation}
\begin{split}
f&=\frac{n_B}{n_B+e^{-\pi\lambda}(1+n_B)}\\
&=\frac{1}{1+e^{-\pi\lambda}(1+n_B)/n_B}=\frac{1}{1+e^{2\pi(\omega-\omega_*)/\kappa}} .
\end{split}
\label{eq:fraction}
\end{equation}
The last step uses detailed balance at the horizon, $(1+n_B)/n_B=e^{2\pi\omega/\kappa}$, which is exact: the
ratio of emission to absorption is a Boltzmann factor even though $n_B$ is not. The Unruh-type flux is the
bath's share, $f$, of the exact in-vacuum flux $e^{-\pi\lambda}$, which is Eq.~\eqref{eq:FD}. Two exact
inputs, the flat in-vacuum flux and detailed balance, thus fix the Fermi--Dirac spectrum. The Fermi
function is the share of the bath, and it has the Fermi--Dirac form because the two populations stand in
the Boltzmann ratio $e^{2\pi(\omega-\omega_*)/\kappa}$. The same step gives the transmission itself,
$|t_\omega|^2=e^{-\pi\lambda}/N_{H^-}=(1-e^{-2\pi\omega/\kappa})/(1+e^{2\pi(\omega_*-\omega)/\kappa})$, which is Kemble's
transmission times $1/(1+n_B)$. For $\omega<0$ the argument goes through for antiparticles, with
$\bar N_{H^-}$ of Eq.~\eqref{eq:NH} and stimulated factors $1+n_B$, and gives the same $f$.

Inverting Eq.~\eqref{eq:FD}, we get
\begin{equation}
\left(2\pi\,\frac{\dd N}{\dd t\,\dd\omega}\right)^{-1}=e^{2\pi\omega/\kappa}+e^{\pi m^2/eE}
=e^{S_t}+e^{S_E}.
\label{eq:series}
\end{equation}
Here $S_t=2\pi\omega/\kappa$ is its value on the winding branch, for either sign of $\omega$. The uniform result~\eqref{eq:kemble} has the same form,
$e^{S_t}(1+e^{S_\zeta})=e^{S_t}+e^{S_E}$, by the sum rule~\eqref{eq:split}. This is why it is exact for
$\omega>0$: for the winding instantons $S_t$ is exactly the detailed-balance exponent and $S_E$ is
exactly the Schwinger exponent, and no other scale enters. For $\omega<0$ the exact spectrum is still
given by Eq.~\eqref{eq:series}, which is the analytic continuation of the winding-sector result through
$\omega=0$. The instanton family, however, is divided at $\omega=0$ by the winding number. The
non-winding loops have $S_t=0$ and give $1+e^{S_E}$ instead of $e^{2\pi\omega/\kappa}+e^{S_E}$, since
no real loop supplies the factor $e^{2\pi\omega/\kappa}<1$. That factor belongs to the winding branch
continued below $\omega=0$; its radial action $2\pi(\omega_*-\omega)/\kappa$ then exceeds $\pi\lambda$, and by
Eq.~\eqref{eq:half} its partner's turning point lies in \LR, at a distance $2q/\alpha>2/\alpha$ from the
other turning point. No hyperbola has this shape, so the continued branch is a complex saddle rather
than a real loop. Its contribution is subdominant, of relative order $e^{-\pi\lambda}$, the order of
two-instanton effects, which a single-instanton calculation does not claim to capture. In the mode
problem both branches are present for every $\omega$, and at $\omega=0$ they exchange the roles of dominant
and subdominant (Appendix~\ref{app:whittaker}).

\subsection{A field switched on at a finite time}\label{sec:switchon}
An eternal field is, of course, an idealization. In practice, a laboratory that
accelerates with \RR\ switches the field on at some value $t_i$ of its own time, i.e.\ on the hyperplane
$T=X\tanh\kappa t_i$ through the bifurcation point; we call this a laboratory switch-on. The vacuum before
the switch-on and the constant field
after it are both boost invariant, so every $t_i$ is equivalent to a sudden switch-on at $T=0$. Then the
past horizon $H^-$ and past null infinity $\mathcal I^-_{\rm R}$ both lie in the field-free region $T<0$, and
the past wedge carries no field. At $T=0$ the state on \RR\ is the free Minkowski vacuum, which is thermal
with respect to boosts~\cite{Bisognano:1976}. Before the switch-on this Unruh bath is in equilibrium, with no
flux, as in the field-free case of Sec.~\ref{sec:unruhstate}. The
field makes the barrier transmitting, and the thermal population that was already there is transmitted to
$\mathcal I^+_{\rm R}$ with probability $|t_\omega|^2$, while pairs are nucleated inside \RR. This is why the
Unruh-type state, rather than $|0,\mathrm{in}\rangle$, is the relevant state after a laboratory switch-on.

The switch-on breaks boost invariance, so the Euclidean section of Sec.~\ref{sec:instantons} no longer
exists globally, and the Rindler time of an instanton's center is no longer an exact zero mode. Each pair
is still described locally by the Schwinger instanton, provided the field is constant within a distance of
order $1/\alpha$ of its center. After nucleation the pair stays in the region with field, so its Killing
energy is conserved and Eq.~\eqref{eq:omegad} still labels it.

Pairs then nucleate at the uniform rate $\Gamma$ of Eq.~\eqref{eq:dN}, but only where the field is on: only
centers with $T_c\ge\tau_0$ contribute, where $\tau_0\sim1/\alpha$ is the distance from the switch-on surface
within which the switch-on cuts off the instanton. A pair whose hyperbola is centered at $(U_c,V_c)$ sends its
positive charge to $\mathcal I^+$ along $U=U_c$, so it reaches $\mathcal I^+_{\rm R}$ if $U_c<0$. Since
$U_cV_c=-d^2$, Eq.~\eqref{eq:omegad} gives its Killing energy as $\omega=\omega_*+\tfrac12\kappa eE\,U_cV_c$, and
$\dd T_c\dd X_c=\dd t\,\dd\omega/eE$. Centers in \RR\ ($V_c>0$) give $\omega<\omega_*$ at the rate of the
instanton plateau~\eqref{eq:instspectrum}. Centers in the past wedge ($V_c<0$), which would give
$\omega>\omega_*$, are excluded, so there is no flux above the edge. Centers in \RR\ with $T_c<\tau_0$ are
excluded too, but these feed only early arrivals. For
$\omega<\omega_*$, and in units $\kappa=1$, a charge arriving at $\mathcal I^+_{\rm R}$ at retarded Rindler time $u$,
with $U_c=-e^{-u}$, comes from $V_c=A\,e^{u}$ with $A=2(\omega_*-\omega)/eE$. The condition $T_c=\frac12(U_c+V_c)\ge\tau_0$ then reads
\begin{equation}
u>u_\omega\equiv\ln\frac{\tau_0+\sqrt{\tau_0^2+A}}{A},
\label{eq:unu}
\end{equation}
which is $u_\omega=\frac12\ln(1/A)$ for $\tau_0\to0$ and $u_\omega\simeq\ln(2\tau_0/A)$ near the edge, $A\ll\tau_0^2$.
At each $\omega<\omega_*$ the plateau is therefore established after the retarded time $u_\omega$, and at late times
the spectrum is the instanton plateau~\eqref{eq:instspectrum} with no flux above the edge. At fixed $\omega$, the
charges arriving at late times come from centers with $T_c\to\infty$, far from the switch-on, where the
background is effectively boost invariant again and the instanton picture of Sec.~\ref{sec:instantons} is
restored. The state, however, retains a memory of the switch-on: the past wedge stays empty of pairs, so the
stationary late-time flux is that of the Unruh-type state and not of $|0,\mathrm{in}\rangle$. The approach
to the edge is slow: $u_\omega$ grows logarithmically as $\omega\to\omega_*$, whatever the value of $\tau_0$. Switching on at an earlier Minkowski time $T_i<0$ instead
admits the past-wedge centers with $T_c>T_i$, and $|0,\mathrm{in}\rangle$ is recovered as $T_i\to-\infty$; the
past-wedge charges then fill the plateau above $\omega_*$, and since they come from arbitrarily far in the
past, the integral of Eq.~\eqref{eq:flat} over $\omega>0$ diverges. The
laboratory switch-on and the eternal field are thus the two limits of a one-parameter family; this mirrors black
holes formed by collapse. There the physical state is the in-vacuum on past null infinity, with no Kruskal
extension, and in the $s$-wave sector its two-point function depends only on the advanced times at which
the null rays through each point leave $\mathcal I^-$. In the region where the Hawking flux forms these
reduce to Kruskal $U$, and the collapse in-vacuum reduces to the Unruh state~\cite{Smerlak:2013}, as the
laboratory switch-on reduces here to the Unruh-type state.

This argument is leading-order semiclassical, and it makes two assumptions. The laboratory must be much
larger than $1/\alpha$, so that the instantons that feed the late-time flux fit inside it. And $\omega$ must
keep its meaning across the switch-on: the gauge~\eqref{eq:gauge} has no component along the switch-on
surface $t=t_i$, so it joins continuously to $A=0$ before it, and no other gauge is needed. The argument
ignores the pairs created by the switch-on itself, which
depend on how the field is switched on and are confined to within about $1/\alpha$ of the switch-on
surface; a smooth switch-on would call for worldline instantons in time-dependent fields. We
expect, but have not shown, that the exact late-time flux after a laboratory switch-on is the Fermi--Dirac
spectrum~\eqref{eq:FD}, edge and Boltzmann tail included. An argument of the kind given by Fredenhagen and
Haag~\cite{Fredenhagen:1990} for black holes formed by collapse should make this precise. They showed that
the late-time Hawking flux is fixed by the short-distance behavior of the state on the horizon at the
moment of formation, which is universal, and found thermal radiation times the barrier transmission. Here a
detector at late times on $\mathcal I^+_{\rm R}$, followed back to the switch-on surface, probes the state
on $H^-$ near the bifurcation point, where it is the Minkowski vacuum; its short-distance behavior gives the
populations $n_B$, and the barrier supplies $|t_\omega|^2$, which is Eq.~\eqref{eq:FD} for $\omega>0$. The
Klein channel needs more, because there the barrier also mixes positive and negative norm and adds the
spontaneous term. The initial state is the free boost-thermal state
on the slice $t=0$, so the exact problem is a quench of the Rindler Hamiltonian: projecting the free
Rindler modes onto the modes of Sec.~\ref{sec:exact} on that slice, and following the outgoing flux and the
charge current $\langle j^\rho\rangle$ along static observers in time. We leave this to future work.

\section{3+1 dimensions}\label{sec:3+1}

With $\dd s^2=-2\kappa\zeta\,\dd t^2+\dd\zeta^2/2\kappa\zeta+\dd\mathbf x_\perp^2$, the instantons are
those of Sec.~\ref{sec:instantons} at fixed $\mathbf x_\perp$. The instanton prediction becomes
$\dd N/\dd t\,\dd\omega\,\dd^2x_\perp=(eE/8\pi^3)\,e^{-\pi m^2/eE}\,\Theta(\omega_*-\omega)$. In the
exact calculation, transverse momentum shifts $m^2\to m^2+k_\perp^2$, and
$\int\!\dd^2k_\perp/(2\pi)^2$ of Eq.~\eqref{eq:FD} gives
\begin{equation}
\frac{\dd N}{\dd t\,\dd\omega\,\dd^2x_\perp}=\frac{eE}{8\pi^3}\,e^{-2\pi\omega/\kappa}\,
\ln\!\left[1+e^{2\pi(\omega-\omega_*)/\kappa}\right].
\label{eq:FD4}
\end{equation}
This reduces to the instanton plateau for $\omega_*-\omega\gg T_U$. Above $\omega_*$ it has a Boltzmann
tail with a linear transverse phase-space factor. In the in-vacuum, Eq.~\eqref{eq:flat} holds mode by
mode with $m\to m_\perp$, and the same integral gives the flat spectrum
\begin{equation}
\frac{\dd N}{\dd t\,\dd\omega\,\dd^2x_\perp}\bigg|_{\rm in}=\frac{eE}{8\pi^3}\,e^{-\pi m^2/eE},
\label{eq:flat4}
\end{equation}
which is the instanton plateau extended to all $\omega$.

\section{Discussion}\label{sec:discussion}

We close with some remarks on how far the construction extends. The instanton construction used two
properties of Rindler space:
the metric is static, with a non-degenerate Killing horizon, and the gauge field vanishes there, so that
the Euclidean section is regular. It therefore extends to metrics
$\dd s^2=-f(\zeta)\,\dd t^2+\dd\zeta^2/f(\zeta)$, for which again $\sqrt{-g}=1$, with a simple zero of $f$ at
the horizon $\zeta_H$. The surface gravity $\kappa_H=f'(\zeta_H)/2$ then sets the Euclidean period
$2\pi/\kappa_H$; for Rindler space, $f=2\kappa\zeta$ and $\kappa_H=\kappa$. In the gauge
$A=E(\zeta-\zeta_H)\,\dd t$, a charge held at fixed $\zeta$ has Killing energy
$\omega(\zeta)=m\sqrt{f(\zeta)}-eE|\zeta-\zeta_H|$. The static instanton sits at the maximum $\zeta_*$ of
$\omega(\zeta)$, as in Sec.~\ref{sec:instantons}, where the acceleration $f'/2\sqrt f$ of a static observer
equals the acceleration $\alpha=eE/m$ that the field gives the charge. Its action,
$S_E^{(n)}=2\pi n\,\omega(\zeta_*)/\kappa_H$, is purely of Boltzmann form, as found for the electric Kaluza--Klein--Melvin
background~\cite{Friedmann:2005}, and $\omega(\zeta_*)$ is the
candidate for the Fermi level of the corresponding spectrum. For the static patch of de Sitter space this gives
$(2\pi/H^2)\big(\sqrt{m^2H^2+e^2E^2}-eE\big)$, the known exponent~\cite{Garriga:1994,Kim:2008,Frob:2014,Cai:2014,Sharma:2017}. Whether
the Fermi--Dirac structure~\eqref{eq:FD} persists there, where the mode problem is also solvable, is an
interesting question. As here, the field would be a test field on a fixed background, and the answer
depends on the state. The Bunch--Davies state is thermal in static time and so plays the role of the
thermal horizon states of Table~\ref{tab:states}, while the in-vacuum used for the de Sitter Schwinger effect~\cite{Garriga:1994,Kim:2008,Frob:2014,Sharma:2017}
need not be. Section~\ref{sec:invac} suggests that the two will agree below the Fermi level and differ
above it.

The thermal factors found here are thermal with respect to boosts, i.e.,\ Rindler time; they are those of the Unruh-type state, and in Schwinger's in-vacuum they survive in the horizon populations~\eqref{eq:NH}. The only periodicity is that of Euclidean
Rindler time, $t_E\sim t_E+2\pi/\kappa$, which is a rotation of the Euclidean plane; Minkowski time is not
compactified. The rotation keeps all the isometries of the plane, so the local rate is the zero-temperature
Schwinger value~\eqref{eq:dN}. A true heat bath imposes a
translation, $T_E\sim T_E+1/T_{\rm b}$, and the rate does change: thresholds appear at
$T_{\rm b}=n\,eE/2m$ at one loop~\cite{Medina:2017}, the one-loop truncation fails at low
$T_{\rm b}$~\cite{Gies:2000}, and lemon-shaped instantons and a worldline sphaleron
appear~\cite{Brown:2018,Gould:2017,Gould:2018}. Compactifying a spatial direction instead, $X\sim X+L$,
also changes the rate~\cite{Samantray:2021}. It is therefore notable that the Rindler problem shows a
smooth, exactly solvable crossover from tunneling to thermal activation. The crossover is controlled by
the Killing energy rather than by the temperature.

A pair whose hyperbolae are centered at $(U_c,V_c)$ has late-time asymptotes $U\to U_c$ for the positive charge and $V\to V_c$ for the negative one. Where each member ends is therefore fixed by the signs of $U_c$ and $V_c$, not by where it was nucleated. Every pair centered in \RR\ ($\omega<\omega_*$) sends its positive charge to $\mathcal I^+_{\rm R}$ and its
partner into the future wedge, behind $H^+$. For $\mathcal N=1$ the partner is nucleated in \LR\ and enters the
future wedge through the left future horizon $V=0$; for $\mathcal N=0$ it is nucleated in \RR\ and falls
through $H^+$. Both kinds of pair therefore straddle the observer's future horizon asymptotically, as Hawking pairs
do, while only the winding ones straddle the horizon at nucleation, in the sense of
Sec.~\ref{sec:rindler}. Only pairs centered in the past wedge ($\omega>\omega_*$) end with one member in \RR, entering through
$H^-$, and the other in \LR. These are the pairs that carry entanglement between the two wedges, beyond the vacuum correlations of
the Unruh bath that both states share (Appendix~\ref{app:unruh}), and they exist only in
$|0,\mathrm{in}\rangle$: they are the second term of Eq.~\eqref{eq:split2}, which fills in the
Fermi edge. The Unruh-type state, and the state after a laboratory switch-on, contain none at leading
semiclassical order. The quark--antiquark pair whose holographic dual has a wormhole on the string
worldsheet~\cite{Jensen:2013,Sonner:2013} is centered at the bifurcation point. In terms of our classification, it
is the static instanton, $\omega=\omega_*$, the boundary between the two classes: its partner approaches
$V=0$ and remains in \LR. The pairs that realize entanglement between \RR\ and \LR\ in Schwinger's
in-vacuum are thus the past-wedge pairs above the Fermi edge.


\section{Conclusions}\label{sec:conclusions}

We studied Schwinger pair production as seen by a uniformly accelerated observer. We gave the worldline
instantons in Rindler coordinates in closed form, and organized them by the Killing energy $\omega$. A winding number $\mathcal N=\Theta(\omega)$ around the
Euclidean horizon links the two periodicities, $2\pi/\alpha$ and $2\pi/\kappa$. Winding instantons nucleate
their pairs across the horizon; non-winding ones nucleate them inside the observer's wedge. The universal
action splits, along the family, into an Unruh--Boltzmann factor and a tunneling factor. The collective
coordinates of the instantons predict a flat Killing-energy spectrum that ends at the static instanton.
Treated uniformly, the barrier smooths this end into a Fermi edge, and the result coincides with the
exact spectrum for $\omega>0$.

The exact Rindler-mode calculation confirms this picture and, more importantly, completes it. In the Unruh-type state,
thermal on the past horizon and empty at past null infinity, whose one-way flux is what the instantons
describe, the spectrum is the Fermi--Dirac distribution~\eqref{eq:FD} at the Unruh temperature, with Fermi
level $\omega_*$. It factorises exactly into the Unruh occupation number and the barrier transmission
coefficient, the exact counterparts of the two pieces of the instanton action, and its form follows from
two exact inputs, the flat in-vacuum flux and detailed balance at the horizon, Eq.~\eqref{eq:fraction}. In
Schwinger's in-vacuum the horizon modes also carry the charges of pairs nucleated in the past wedge, which
fill in the Fermi edge and make the spectrum flat. The two states therefore agree with each other, and with
the instantons, below $\omega_*$, and differ above it. The parameter $\kappa$ drops out of all
physical results. The observer's acceleration enters through the horizon-straddling
rate~\eqref{eq:straddle}.

In closing, we note that we worked with a charged scalar field rather than a spinor, and in $1+1$ dimensions with
the $3+1$ case obtained mode by mode, a constant and eternal field, and no back-reaction. Each suggests a
next step. For spinor QED the Unruh occupation of the horizon becomes Fermi--Dirac, and the interplay with
the Fermi--Dirac form found here for bosons should be worked out. Time-dependent fields, and an exact
treatment of the laboratory switch-on, would test the claim of Sec.~\ref{sec:switchon} beyond leading
order. Finite-size detectors, coupled to the charge current along static worldlines, would turn the spectra
into observables. Finally, the static instanton and its Boltzmann form carry over to charged black holes~\cite{Gibbons:1975},
where the same structure should organize pair production outside the horizon.

\appendix
\section{Fluctuation prefactor in Rindler coordinates}\label{app:prefactor}
Here we derive the rate density~\eqref{eq:dN} with the worldline path integral written directly on the
Euclidean Rindler section.

For a charged scalar the one-loop effective action is
\begin{equation}
\begin{split}
W&=\ln\det\big(-D^2+m^2\big)\\
&=-\int_0^\infty\frac{\dd s}{s}\,e^{-m^2s}\int\dd^2x\,\sqrt g\;K(x,x;s),
\end{split}
\label{eq:Wproper}
\end{equation}
where $K(x,x';s)$ is the kernel of $e^{sD^2}$, i.e.\ the worldline path integral
$K(x,x';s)=\int\mathcal Dx\,e^{-S[x]}$ over paths from $x'$ to $x$ in proper time $s$, with
\begin{equation}
S[x]=\int_0^s\dd\tau\Big(\tfrac14\,g_{ij}\dot x^i\dot x^j-ie\,A_i\dot x^i\Big).
\label{eq:wlaction}
\end{equation} Here $W$ is the Euclidean effective action, $e^{-W}=\int\mathcal D\phi\,\mathcal D\phi^*\,e^{-S_E}=\det(-D^2+m^2)^{-1}$,
which is why the determinant of the complex scalar enters with a positive sign. The vacuum decay
probability per unit volume is $2\,{\rm Im}\,W$ divided by the volume, with the contour of the negative mode
rotated so that ${\rm Im}\,W>0$. On
the Euclidean section of Sec.~\ref{sec:instantons} the metric is
$2\kappa\zeta\,\dd t_E^2+\dd\zeta^2/2\kappa\zeta$, so $\sqrt g=1$ and $\dd^2x\sqrt g=\dd t_E\,\dd\zeta$.

The Euclidean section is the flat plane, and the
field is constant on it, so the worldline action is quadratic. Its semiclassical (Van Vleck--Morette)
form~\cite{BekensteinParker:1981} is then exact,
\begin{equation}
K(x,x';s)=\frac{1}{2\pi}\,\frac{\sqrt{\det\!\big(-\partial_i\partial'_jS_{\rm cl}\big)}}{\big[g(x)g(x')\big]^{1/4}}
\,e^{-S_{\rm cl}(x,x';s)} ,
\label{eq:VVM}
\end{equation}
where $S_{\rm cl}$ is the action of the classical path from $x'$ to $x$ in time $s$, including the Wilson
line. The determinant and the factor $[g(x)g(x')]^{-1/4}$ together form a bi-scalar, so
Eq.~\eqref{eq:VVM} may be evaluated in any coordinates; in Cartesian coordinates on the plane, for a
magnetic field $B$, $S_{\rm cl}=\tfrac{eB}{4}\coth(eBs)\,|x-x'|^2$ up to a phase that vanishes at
coincident points, and~\cite{Schwinger:1951}
\begin{equation}
K(x,x;s)=\frac{eB}{4\pi\sinh(eBs)} .
\end{equation}
As $B\to0$ this reduces to the free kernel $(4\pi s)^{-1}$, which fixes the normalization $1/2\pi$ in
Eq.~\eqref{eq:VVM} for the action~\eqref{eq:wlaction}.
This is a scalar and independent of $x$. In particular it is the same in the coordinates $(t_E,\zeta)$:
the horizon at $\rho=0$ is a regular point of the plane, and nothing in Eq.~\eqref{eq:VVM} refers to it.
The continuation from the Lorentzian field turns the magnetic coupling into the real term
$-eE\zeta\dot t_E$ of Eq.~\eqref{eq:LE}, which amounts to $eB\to-ieE$ and
$K(x,x;s)=eE/4\pi\sin(eEs)$.

The kernel has poles at $s_n=n\pi/eE$. At $s=s_n$ every classical
path from $x$ back to $x$ closes after going $n$ times round a circle of radius $1/\alpha$ through $x$:
these are the instantons~\eqref{eq:w} and their $n$-fold covers, of action $n\pi m^2/eE$. The
one-parameter family of such circles through a given $x$ is the caustic responsible for the pole. Near
$s_n$, $\sin(eEs)\simeq(-1)^neE\,(s-s_n)$. The contour passes each pole on a small half circle, so
${\rm Im}\,W$ is $\pi$ times the residue, which gives
\begin{equation}
\frac{2\,{\rm Im}\,W}{\int\dd t_E\,\dd\zeta}=\frac{eE}{2\pi}\sum_{n=1}^\infty\frac{(-1)^{n+1}}{n}\,
e^{-n\pi m^2/eE},
\end{equation}
which is Eq.~\eqref{eq:Gamma2}. The integral over the point $x$ of the loop is equivalent to an integral
over the center of the circle, a translation with unit Jacobian. In the Rindler coordinates of the
center, after continuing back to Lorentzian time, this is $\dd t\,\dd\zeta_c$. The $n=1$ term therefore
gives $\dd N=\Gamma\,\dd t\,\dd\zeta_c$ with $\Gamma=(eE/2\pi)e^{-\pi m^2/eE}$, which is
Eq.~\eqref{eq:dN}. Its zero modes, which are the translations of the center in the inertial frame, are
the Rindler time and the Rindler position of the center. By Eq.~\eqref{eq:omegad}, the latter is the
Killing energy. The $n$-fold loops wind $n\mathcal N$ times around the horizon, as in
Sec.~\ref{sec:instantons}. They enter the vacuum persistence probability, not the mean number of pairs.

The Rindler frame enters this calculation only through the range of the collective coordinates, which is
what Sec.~\ref{sec:spectrum} uses. The fluctuation determinant is the same for every member of the family,
which is why the prefactor of Eq.~\eqref{eq:instspectrum} is independent of $\omega$.

\section{Exact reflection and transmission coefficients}\label{app:whittaker}
In this appendix we derive the transmission coefficient~\eqref{eq:t2}. We set $eE=1$, so that
$\lambda=m^2$, and use the dimensionless boost frequency $\nu\equiv\omega/\kappa$ and Rindler time
$\eta\equiv\kappa t$. The modes are $\phi=e^{-i\nu\eta}R(\rho)$, the local energy in Eq.~\eqref{eq:radial}
is $\varepsilon=\nu+\tfrac12\rho^2$, and $\nu_*\equiv\omega_*/\kappa=\lambda/2$.

With $x=\rho^2$ we have $\dd/\dd s=\rho\,\dd/\dd\rho=2x\,\dd/\dd x$,
and Eq.~\eqref{eq:radial} becomes
\begin{equation}
4x^2R''+4xR'+\Big[\big(\nu+\tfrac x2\big)^2-\lambda x\Big]R=0,\nonumber
\end{equation}
where a prime denotes $\dd/\dd x$. The substitution $R=x^{-1/2}W$ removes the first-derivative term,
\begin{equation}
W''+\left[\frac1{16}+\frac{\nu-\lambda}{4x}+\frac{1+\nu^2}{4x^2}\right]W=0 .\nonumber
\end{equation}
Finally, with $z=ix/2$ this is Whittaker's equation~\cite{DLMF},
\begin{equation}
\frac{\dd^2W}{\dd z^2}+\left[-\frac14+\frac{\kappa_W}{z}+\frac{\frac14-\mu^2}{z^2}\right]W=0,
\label{eq:whittaker}
\end{equation}
with indices $\kappa_W=\tfrac i2(\lambda-\nu)$ and $\mu=\tfrac i2\,\nu$.

Near the horizon, $M_{\kappa_W,\pm\mu}(z)\simeq z^{1/2\pm\mu}$, so
\begin{equation}
x^{-1/2}M_{\kappa_W,\pm\mu}(z)\simeq\Big(\frac i2\Big)^{1/2}\Big(\frac i2\Big)^{\pm i\nu/2}\rho^{\pm i\nu}.
\label{eq:Mhor}
\end{equation}
With the time dependence $e^{-i\nu\eta}$, $\rho^{+i\nu}=e^{i\nu s}$ is a function of $\eta-s$ and so moves
away from the horizon: it is the wave emerging from $H^-$. Likewise $\rho^{-i\nu}$ is the wave falling into
$H^+$. The factor $|(i/2)^{\pm i\nu/2}|=e^{\mp\pi\nu/4}$ in Eq.~\eqref{eq:Mhor} has to be kept when
amplitudes are compared. At large $x$, Eq.~\eqref{eq:whittaker} is invariant under $z\to-z$,
$\kappa_W\to-\kappa_W$, so its two independent large-$x$ solutions are $W_{\kappa_W,\mu}(z)$ and
$W_{-\kappa_W,\mu}(ze^{-i\pi})$. Using $W_{\kappa,\mu}(z)\simeq e^{-z/2}z^{\kappa}$,
\begin{equation}
x^{-1/2}W_{-\kappa_W,\mu}(ze^{-i\pi})\propto\rho^{-1+i(\nu-\lambda)}\,e^{+i\rho^2/4},
\end{equation}
while $x^{-1/2}W_{\kappa_W,\mu}(z)\propto\rho^{-1-i(\nu-\lambda)}e^{-i\rho^2/4}$. These are the two WKB waves: at large $\rho$, $\sqrt{\varepsilon^2-m^2\rho^2}\simeq\tfrac12\rho^2+\nu-\lambda$,
so 
\[\int\!\sqrt{\varepsilon^2-m^2\rho^2}\,\dd s\simeq\rho^2/4+(\nu-\lambda)\ln\rho
\]
and the amplitude
$(\varepsilon^2-m^2\rho^2)^{-1/4}\simeq\sqrt2/\rho$. Since we have $\varepsilon>0$ at large $\rho$ for either sign of
$\nu$, the wave $e^{+i\rho^2/4}$ is the one leaving through $\mathcal I^+_{\rm R}$. The scattering
solution is the one with only this wave at infinity, 
\[R=x^{-1/2}W_{-\kappa_W,\mu}(ze^{-i\pi}).\]

We need the horizon content of this solution. The connection
formula~\cite{DLMF}
\begin{equation}
\begin{split}
W_{\kappa,\mu}(z)={}&\frac{\Gamma(-2\mu)}{\Gamma(\frac12-\mu-\kappa)}M_{\kappa,\mu}(z)\\
&+\frac{\Gamma(2\mu)}{\Gamma(\frac12+\mu-\kappa)}M_{\kappa,-\mu}(z),
\end{split}
\end{equation}
applied with $\kappa\to-\kappa_W$ and $z\to ze^{-i\pi}$, together with
$M_{-\kappa,\pm\mu}(ze^{-i\pi})=-ie^{\mp i\pi\mu}M_{\kappa,\pm\mu}(z)$~\cite{DLMF}, gives
\begin{equation}
\begin{aligned}
R&=x^{-1/2}\big[\,\mathfrak a\,M_{\kappa_W,\mu}(z)+\mathfrak b\,M_{\kappa_W,-\mu}(z)\big],\\
\mathfrak a&=-ie^{-i\pi\mu}\,\frac{\Gamma(-2\mu)}{\Gamma(\frac12-\mu+\kappa_W)},\\
\mathfrak b&=-ie^{i\pi\mu}\,\frac{\Gamma(2\mu)}{\Gamma(\frac12+\mu+\kappa_W)} .
\end{aligned}
\end{equation}
With $2\mu=i\nu$ the arguments are
\begin{equation}
\tfrac12-\mu+\kappa_W=\tfrac12+\tfrac i2(\lambda-2\nu),\quad \tfrac12+\mu+\kappa_W=\tfrac12+\tfrac i2\lambda ,
\end{equation}
and the identities $|\Gamma(iy)|^2=\pi/(y\sinh\pi y)$ and $|\Gamma(\tfrac12+iy)|^2=\pi/\cosh\pi y$ give
\begin{equation}
|\mathfrak a|^2=\frac{e^{\pi\nu}\cosh\pi(\lambda/2-\nu)}{\nu\sinh\pi\nu},\quad
|\mathfrak b|^2=\frac{e^{-\pi\nu}\cosh(\pi\lambda/2)}{\nu\sinh\pi\nu}.
\end{equation}
Writing $R\simeq a\,\rho^{i\nu}+b\,\rho^{-i\nu}$ at the horizon and using Eq.~\eqref{eq:Mhor}, we have 
$|a|=|\mathfrak a|e^{-\pi\nu/4}$ and $|b|=|\mathfrak b|e^{\pi\nu/4}$ up to a common factor, so the ratio of the
wave falling into $H^+$ to the wave emerging from $H^-$ is
\[
\left|\frac{b}{a}\right|^2=\frac{e^{-\pi\nu}\cosh(\pi\lambda/2)}{\cosh\pi(\lambda/2-\nu)} ,
\]
which is Eq.~\eqref{eq:r2}.

Equation~\eqref{eq:radial} has no first-derivative term in $s$, so the
Wronskian $\mathcal F={\rm Im}\big(R^*\,\dd R/\dd s\big)$ is independent of $s$; up to normalization it is
the radial Klein--Gordon current. At the horizon, $\mathcal F=\nu\,(|a|^2-|b|^2)$. At infinity only the
outgoing wave is present. We write it in WKB form,
$R\simeq c\,(\varepsilon^2-m^2\rho^2)^{-1/4}e^{i\int\sqrt{\varepsilon^2-m^2\rho^2}\,\dd s}$, which defines its
amplitude $c$; the factor $(\varepsilon^2-m^2\rho^2)^{-1/4}$ normalizes the current, so that $\mathcal F=|c|^2>0$. Define the transmission $|t_\omega|^2=|c|^2/(|\nu|\,|a|^2)$ and the reflection
$|r_\omega|^2=|b/a|^2$. Equating the two values of $\mathcal F$ gives
\begin{equation}
|r_\omega|^2+|t_\omega|^2=1\quad(\nu>0),\quad |r_\omega|^2-|t_\omega|^2=1\quad(\nu<0).
\end{equation}
The second relation is for channel~(ii): for $\nu<0$ the horizon waves have
negative Klein--Gordon norm (antiparticles), while the transmitted wave has positive norm. Thus
$|t_\omega|^2=\pm\big(1-|b/a|^2\big)$ for $\nu\gtrless0$. With this ratio the numerator simplifies,
\begin{equation}
\cosh\pi\big(\tfrac\lambda2-\nu\big)-e^{-\pi\nu}\cosh\tfrac{\pi\lambda}2=e^{-\pi\lambda/2}\sinh\pi\nu ,
\end{equation}
and both signs of $\nu$ give Eq.~\eqref{eq:t2},
\begin{equation}
|t_\omega|^2=\frac{e^{-\pi\lambda/2}\,\sinh\pi|\nu|}{\cosh\pi(\nu-\lambda/2)} .\nonumber
\end{equation}
As a check, $|t_\omega|^2\to0$ as $\lambda\to\infty$ at fixed
$\nu$, and for $\nu\gg\nu_*$ we get $|t_\omega|^2\to1$, the passage over the barrier.

In Sec.~\ref{sec:exact} the closed forms~\eqref{eq:t2} and~\eqref{eq:r2} were written in the factorized
form~\eqref{eq:rtfactor}, with the barrier actions~\eqref{eq:Swnw}. In the variables of this appendix, $S_{\rm w}=\pi(\lambda-2\nu)$, $S_{\rm nw}=\pi\lambda$, and the horizon
factor is $|1-e^{-2\pi\nu}|$. The same factors appear in the vacuum-persistence amplitude of
Refs.~\cite{Gabriel:2000,Berkooz:2003,Russo:2009}. Below we show that $S_{\rm w}$ and $S_{\rm nw}$ are the
two values of the WKB tunneling integral across the barrier, and that they are the barrier actions of
the winding and the non-winding instantons of Sec.~\ref{sec:instantons}.

\begin{figure}[t]
\centering
\includegraphics[width=0.95\columnwidth]{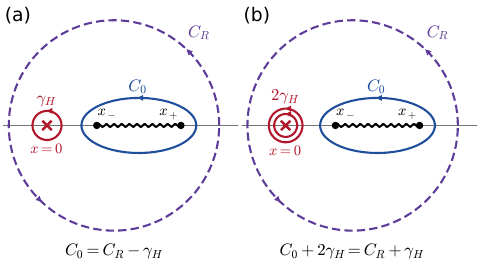}
\caption{The WKB integral of $\sqrt Q/2x$ in the complex $x=\rho^2$ plane (schematic; all contours
anticlockwise). The cut joins the turning points $x_\pm$, the horizon $x=0$ is a simple pole with residue
$-|\nu|/2$, and the large circle $C_R$ ($x=R\,e^{i\theta}$, $R\to\infty$) picks up the $1/x$ term at infinity, giving $-i\pi(\lambda-\nu)$.
(a)~The contour $C_0$ around the cut, which gives the action along the real $\rho$ axis, is $C_R-\gamma_H$.
(b)~Adding two circuits of the horizon, $2\gamma_H$, which is one circuit in the $\rho$ plane, gives
$C_R+\gamma_H$ and the other action. For $\nu>0$, $C_0$ gives $S_{\rm w}$ and $C_0+2\gamma_H$ gives
$S_{\rm nw}$; for $\nu<0$ the roles are exchanged.}
\label{fig:contour}
\end{figure}

In the variable $x=\rho^2$ the WKB integral of Sec.~\ref{sec:exact} reads
\begin{equation}
\int\!\sqrt{\varepsilon^2-m^2\rho^2}\,\dd s=\int\!\frac{\sqrt{Q(x)}}{2x}\,\dd x,
\end{equation}
with $Q(x)=(\nu+x/2)^2-\lambda x$. The zeros of $Q$,
\begin{equation}
x_\pm=2(\lambda-\nu)\pm2\sqrt{\lambda(\lambda-2\nu)} ,
\end{equation}
are the turning points in either channel (for $\nu<0$ the inner one lies on $V_-$). Between them $Q<0$,
and the tunneling action is the modulus of the integral taken once around both turning points. With $x=2\zeta/\kappa$
this is the radial instanton integral of Eq.~\eqref{eq:Szeta}: at fixed Killing energy the
worldline momentum $p_\zeta$ and the WKB momentum of the mode are the same function, by the
Hamilton--Jacobi relation. Both actions can therefore be read off Eq.~\eqref{eq:Szeta} directly. The winding
enters there only through $\sqrt{\zeta_+\zeta_-}=\kappa|\omega|/2\omega_*\alpha^2$, and taking the other branch
of this square root, $-\sqrt{\zeta_+\zeta_-}$, gives the other action, larger by
$2\pi m\alpha\sqrt{\zeta_+\zeta_-}/\kappa=2\pi|\omega|/\kappa=S_t$. The contour integration makes this formal,
without doing the integral: the change of branch is a circuit of the horizon pole (Fig.~\ref{fig:contour}). We take the branch
of $\sqrt Q$ that behaves as $x/2$ at large $x$, with its cut along $[x_-,x_+]$. The integrand then has
only two other singularities. One is a simple pole at the horizon, $x=0$. To the left of the cut both
factors of $Q=\tfrac14(x-x_+)(x-x_-)$ are negative, so $\sqrt Q=-|\nu|$ at $x=0$, and the residue is
$-|\nu|/2$. The other is at infinity, where $\sqrt Q/2x\simeq\frac14-(\lambda-\nu)/2x$. A contour $C_0$
around the cut alone can be expanded into a large circle $C_R$, $x=R\,e^{i\theta}$ with $R\to\infty$; on the way it crosses the horizon pole,
whose circuit $\gamma_H$ must be subtracted, so that $C_0=C_R-\gamma_H$ [Fig.~\ref{fig:contour}(a)]. The
integral round $C_R$ is $2\pi i$ times the coefficient $-(\lambda-\nu)/2$ of $1/x$ at infinity, i.e.\ $-i\pi(\lambda-\nu)$, and that
round $\gamma_H$ is $2\pi i\times(-|\nu|/2)=-i\pi|\nu|$. This gives
\begin{equation}
\begin{split}
\oint_{C_0}\frac{\sqrt Q}{2x}\,\dd x&=-i\pi\big(\lambda-\nu-|\nu|\big)\\
&=-i\,\frac{\pi m^2}{eE}\Big(1-\frac{\omega+|\omega|}{2\omega_*}\Big),
\end{split}
\end{equation}
using $\nu=\omega/\kappa$ and $\pi\lambda=2\pi\omega_*/\kappa$. Its modulus is the radial action
$S_\zeta$ of Eq.~\eqref{eq:Szeta}: $S_{\rm w}$ for $\omega>0$ and $S_{\rm nw}$ for $\omega<0$. Each circuit
$\gamma_H$ of the horizon adds $-i\pi|\nu|=-i\pi|\omega|/\kappa$. Since $x=\rho^2$, one circuit
of the horizon in the $\rho$ plane is two circuits in the $x$ plane, and the contour $C_0+2\gamma_H=C_R+\gamma_H$ [Fig.~\ref{fig:contour}(b)] gives
\begin{equation}
\oint_{C_0+2\gamma_H}\frac{\sqrt Q}{2x}\,\dd x=-i\,\frac{\pi m^2}{eE}\Big(1-\frac{\omega-|\omega|}{2\omega_*}\Big),
\end{equation}
whose modulus is the other action: $S_{\rm nw}$ for $\omega>0$ and $S_{\rm w}$ for $\omega<0$. The two
horizon circuits contribute $2\pi|\omega|/\kappa$, which is the thermal action $S_t$ of Eq.~\eqref{eq:St}
on the winding branch. The two actions therefore differ by one circuit of the horizon in the complex
$\rho$ plane, as the winding and non-winding instantons differ by one winding around the Euclidean
horizon, and by the same amount $S_t$.

Each factor in Eq.~\eqref{eq:rtfactor} comes from one of the Gamma
functions in $\mathfrak a$ and $\mathfrak b$. The barrier factors come from
$|\Gamma(\tfrac12+iS/2\pi)|^2=\pi/\cosh(S/2)$, with $S=S_{\rm w}$ and $S_{\rm nw}$; this is the same
Gamma function that gives Kemble's formula, and its index $\tfrac12$ comes from the substitution
$R=x^{-1/2}W$. The horizon factor comes from $|\Gamma(i\nu)|^2=\pi/\nu\sinh\pi\nu$. It reflects the
fact that the two horizon waves $\rho^{\pm i\nu}$ differ by a factor $e^{2\pi\nu}$ when continued once
around $x=0$. For $\nu>0$, $1-e^{-2\pi\nu}=1/(1+n_B)$, so in the flux it combines with the Bose factor into
$e^{-2\pi\nu}$, and $e^{-2\pi\nu}/(1+e^{S_{\rm w}})=e^{-\pi\lambda}/(1+e^{2\pi(\nu-\nu_*)})$. This is how the Fermi--Dirac form of Eq.~\eqref{eq:FD} appears in the mode
functions; its physical origin is given by Eq.~\eqref{eq:fraction}.

Both actions appear for either sign of $\omega$; the sign decides only which
of them is the tunneling action along the real $\rho$ axis. For $\omega>0$ it is $S_{\rm w}$, and
$1+e^{-S_{\rm nw}}=1+e^{-\pi m^2/eE}$ enters the reflected wave through the contour $C_0+2\gamma_H$. For
$\omega<0$ the roles are exchanged. The exchange happens at $\omega=0$, where the inner turning point,
$x_-\simeq\nu^2/\lambda$, reaches the horizon. This is the mode counterpart of the loop that passes
through the horizon at $\omega=0$ (Sec.~\ref{sec:instantons}). For $\nu=O(1)$ and large $\lambda$,
Eq.~\eqref{eq:whittaker} falls within the exact WKB analysis of the Whittaker equation by Koike and
Takei~\cite{Koike:2011}, where $1+e^{-S_{\rm nw}}$ and $1+e^{-S_{\rm w}}$ appear as the Stokes multipliers
of the configuration on which our problem lies, with their parameter equal to $-\tfrac12\pm\tfrac i2\nu$.

\section{Unruh populations on the past horizon}\label{app:unruh}
Here we derive the populations $n_B$ of the horizon modes, used in Sec.~\ref{sec:unruhstate}, by
projecting the horizon data of a Rindler mode onto inertial plane waves along the
horizon~\cite{Unruh:1976,Crispino:2008}. We use $\nu$ and $\eta$ as in Appendix~\ref{app:whittaker}, and
null coordinates $U=T-X$, $V=T+X$, so that $U=-\rho\,e^{-\eta}$ and $V=\rho\,e^{\eta}$ in \RR. The past
horizon $H^-$ is $V=0$, $U<0$, and $U$ is an affine parameter along it.

Near the horizon the mode emerging from $H^-$ is $e^{-i\nu\eta}\rho^{i\nu}=e^{-i\nu(\eta-s)}$ (Appendix~\ref{app:whittaker}), and on $H^-$, $\eta-s=-\ln(-U)$. Its data on $H^-$ are therefore
\begin{equation}
f_\nu(U)=(-U)^{i\nu},\quad U<0 .
\label{eq:fhor}
\end{equation}
In the field expansion $\phi=\sum(a\,f+b^\dagger f^*)$ on \RR, the operator $a_\nu$ multiplying $f_\nu$
annihilates a particle emerging from $H^-$ for $\nu>0$; for $\nu<0$, $f_\nu$ has negative norm and
multiplies the creation operator of an antiparticle. Since the gauge~\eqref{eq:gauge} vanishes on the
horizon, these data do not depend on $E$.

The Unruh-type state, like the Minkowski vacuum at $E=0$, is the vacuum with
respect to $U$ on the horizon. Its mode functions there are the plane waves
$g_k=(4\pi|k|)^{-1/2}e^{ikU}$, of positive frequency for $k<0$ and negative frequency for $k>0$. On the
null surface $V=0$ the Klein--Gordon product is
\[\langle g,f\rangle=i\int\dd U\,(g^*\partial_Uf-f\,\partial_Ug^*),\] with no gauge term since $A_U=0$
there. With $y=-U$ the product of $g_k$ with $f_\nu$ reduces to
\[\int_0^\infty\dd y\,y^{s-1}e^{\pm i|k|y}=\Gamma(s)(\mp i|k|)^{-s},\] and since
$|(\mp i|k|)^{-i\nu}|=e^{\mp\pi\nu/2}$,
\begin{equation}
|\langle g_k,f_\nu\rangle|^2=\frac{|\Gamma(1+i\nu)|^2}{\pi|k|}\,e^{-\pi\nu\,{\rm sgn}\,k} .
\label{eq:planeproj}
\end{equation}
The plane waves are normalized as $\langle g_k,g_{k'}\rangle=-{\rm sgn}(k)\,\delta(k-k')$. The horizon
mode has norm $\langle f_\nu,f_{\nu'}\rangle=2\nu\int_0^\infty\dd y\,y^{i(\nu'-\nu)-1}=4\pi\nu\,\delta(\nu-\nu')$,
so for $\nu>0$ the unit-normalized mode is $\hat f_\nu=f_\nu/\sqrt{4\pi\nu}$. Its Bogoliubov coefficients
are its products with the positive- and negative-frequency plane waves,
\begin{equation}
\alpha_{\nu k}=\langle g_k,\hat f_\nu\rangle\ \ (k<0),\quad \beta_{\nu k}=\langle g_k,\hat f_\nu\rangle\ \ (k>0),
\end{equation}
and by Eq.~\eqref{eq:planeproj}, with $|\Gamma(1+i\nu)|^2=\pi\nu/\sinh\pi\nu$,
\begin{equation}
|\alpha_{\nu k}|^2=\frac{e^{\pi\nu}}{4\pi|k|\sinh\pi\nu},\quad
|\beta_{\nu k}|^2=\frac{e^{-\pi\nu}}{4\pi|k|\sinh\pi\nu} .
\label{eq:albe}
\end{equation}
The number of $U$-quanta in the mode is the sum of $|\beta_{\nu k}|^2$ over $k$. For two modes $\nu$ and
$\nu'$ the product $\beta_{\nu k}\beta^*_{\nu'k}$ depends on $k$ as $k^{i(\nu'-\nu)}/k$, and with $\ell=\ln k$,
\begin{equation}
\int_0^\infty\frac{\dd k}{k}\,k^{i(\nu'-\nu)}=\int_{-\infty}^\infty\dd\ell\,e^{i(\nu'-\nu)\ell}=2\pi\,\delta(\nu-\nu').
\label{eq:deltanu}
\end{equation}
The factor $\int\dd k/k$, which diverges for $\nu=\nu'$, is thus $2\pi\delta(0)$ in boost frequency: a mode
of definite $\nu$ is not normalisable, just as a plane wave is not. The same factor appears for $k<0$,
because a boost, $U\to e^{-\beta}U$, rescales $k$ and leaves $\dd k/|k|$ invariant. Hence
\begin{equation}
\begin{split}
\langle a^\dagger_\nu a_{\nu'}\rangle&=\int_0^\infty\dd k\,\beta_{\nu k}\beta^*_{\nu'k}\\
&=\frac{e^{-\pi\nu}}{2\sinh\pi\nu}\,\delta(\nu-\nu')=n_B\,\delta(\nu-\nu'),
\end{split}
\label{eq:nBderiv}
\end{equation}
with $n_B=1/(e^{2\pi\nu}-1)$. As a check, $\int\dd k\,(|\alpha_{\nu k}|^2-|\beta_{\nu k}|^2)$ gives
$\delta(\nu-\nu')$, the unit norm of $\hat f_\nu$.
For $\nu<0$ the mode has negative norm, the roles of $\alpha$ and $\beta$ are exchanged, and the
antiparticles have $n_B(|\nu|)$. The ratio $|\alpha_{\nu k}|^2/|\beta_{\nu k}|^2=e^{2\pi\nu}=(1+n_B)/n_B$
is the detailed-balance relation used in Eq.~\eqref{eq:fraction}.

Equivalently, the combination $F_\nu=(-U+i0)^{i\nu}$, which equals $f_\nu$ for $U<0$ and
$e^{-\pi\nu}U^{i\nu}$ for $U>0$, is analytic and bounded in the lower half of the complex $U$ plane, and
so is of purely positive frequency. Its piece at $U>0$ lies on the horizon of \LR, where $\partial_\eta$ is
past directed, so $U^{i\nu}$ there is the complex conjugate of a positive-frequency antiparticle mode of
\LR\ and multiplies $b^{\rm L\dagger}_\nu$. The operator that multiplies $F_\nu$ is therefore proportional to
$a_\nu-e^{-\pi\nu}b^{\rm L\dagger}_\nu$, and with its partner from the continuation that starts in \LR,
the annihilation operators of the state are
\begin{equation}
A_\nu=\frac{a_\nu-e^{-\pi\nu}\,b^{\rm L\dagger}_\nu}{\sqrt{1-e^{-2\pi\nu}}},\quad
B_\nu=\frac{b^{\rm L}_\nu-e^{-\pi\nu}\,a^\dagger_\nu}{\sqrt{1-e^{-2\pi\nu}}},
\end{equation}
with $[A_\nu,A^\dagger_\nu]=[B_\nu,B^\dagger_\nu]=1$ and $[A_\nu,B_\nu]=0$. Inverting,
$a_\nu=(A_\nu+e^{-\pi\nu}B^\dagger_\nu)/\sqrt{1-e^{-2\pi\nu}}$, which gives Eq.~\eqref{eq:nBderiv} again.
The condition $A_\nu|\cdot\rangle=0$ says that in this state removing a particle from \RR\ is equivalent to
adding an antiparticle to \LR, with amplitude $e^{-\pi\nu}$: each particle in \RR\ is paired with an
antiparticle in \LR. These are the charged Unruh modes of Refs.~\cite{Berkooz:2003,Berkooz:2004}.

Appendix~\ref{app:invac} repeats the projection with the field on, where the in-modes on $H^-$ are no
longer plane waves and give the populations~\eqref{eq:NH} instead.

\section{Rindler content of the in-vacuum}\label{app:invac}
Here we derive the three results of Sec.~\ref{sec:invac}: the flat flux~\eqref{eq:flat}, the empty past
null infinity of \RR, and the horizon populations~\eqref{eq:NH}. The method is that of
Appendix~\ref{app:unruh}, with the plane waves on $H^-$ replaced by the in-modes of the constant field. We
first construct the in-modes and the Rindler modes, and then project the Rindler modes onto the in-modes
on three surfaces: $\mathcal I^+_{\rm R}$, $\mathcal I^-_{\rm R}$ and $H^-$. We set $eE=1$, so $\lambda=m^2$,
and use $\nu$ and $\eta$ as in Appendix~\ref{app:whittaker}, with $U=T-X$, $V=T+X$, and
$\dd s^2=-\dd U\,\dd V$.

The covariant derivative is $D_\mu=\partial_\mu-ieA_\mu$,
and the field equation is $(D_\mu D^\mu-m^2)\phi=0$, which in null coordinates reads
\begin{equation}
2\big(D_UD_V+D_VD_U\big)\phi+m^2\phi=0 .
\label{eq:KGnull}
\end{equation}
A constant field has no gauge in which all its symmetries are manifest: a translation in $U$ or $V$ shifts
the potential, and is a symmetry only when combined with a gauge transformation. We therefore use three
gauges, each adapted to one symmetry and to one family of modes:
\begin{itemize}
\item the symmetric gauge $eA=\tfrac14(V\dd U-U\dd V)=\tfrac12\rho^2\dd\eta$, which is the gauge~\eqref{eq:gauge}
of the main text: it vanishes on the horizon and is invariant under boosts; the Rindler modes $e^{-i\nu\eta}R(\rho)$ are written in it;
\item the $U$-axial gauge $eA=-\tfrac12U\dd V$, invariant under translations in $V$; the positive-frequency
in-modes are simplest in it;
\item the $V$-axial gauge $eA=\tfrac12V\dd U$, invariant under translations in $U$; the negative-frequency
in-modes are simplest in it.
\end{itemize}
They differ by gauge transformations, $\phi_U=e^{-iUV/4}\phi_{\rm sym}$ and $\phi_V=e^{iUV/4}\phi_{\rm sym}$.
The Klein--Gordon product on a surface of constant $V$,
\begin{equation}
\langle f,g\rangle=i\int\dd U\,\big[f^*D_Ug-g\,(D_Uf)^*\big],
\label{eq:KGV}
\end{equation}
and its analogue on a surface of constant $U$, are gauge invariant, so each product may be evaluated in
whichever gauge is convenient. On the past horizon $V=0$ the three gauges coincide: the phases
$e^{\pm iUV/4}$ are unity and $A_U=0$ in all three.

The in-vacuum is annihilated by the operators of the positive-frequency in-modes $u_k$ and of the
conjugates of the negative-frequency in-modes $w_k$. As in Appendix~\ref{app:unruh}, the mean number $N$ of
in-vacuum quanta in a Rindler mode $f$ of positive norm is its negative-frequency weight
$\sum_k|\langle w_k,f\rangle|^2$ divided by its norm, which is the difference of the positive- and
negative-frequency weights. Equivalently,
\begin{equation}
\frac{N}{1+N}=\frac{\sum_k|\langle w_k,f\rangle|^2}{\sum_k|\langle u_k,f\rangle|^2}.
\label{eq:Nratio}
\end{equation}
For a mode of negative norm the roles of $u_k$ and $w_k$ are exchanged.

In the $U$-axial gauge, $eA_U=0$ and $eA_V=-U/2$, so $D_U=\partial_U$ and
$D_V=\partial_V+iU/2$. The potential does not depend on $V$, so we can take $\phi=e^{-ikV}\chi(U)$, with $k$
the canonical light-cone momentum. Then
\begin{equation}
D_V\,e^{-ikV}\chi=-ip\,e^{-ikV}\chi,\quad p\equiv k-\tfrac U2 ,
\end{equation}
where $p$ is the kinetic light-cone momentum. It vanishes on the null line $U=2k$, which a classical
charge of canonical momentum $k$ approaches asymptotically: the hyperbola of a positive charge has the
asymptote $U\to U_c=2k$. Since the metric has no $(\dd U)^2$ term,
Eq.~\eqref{eq:KGnull} contains only first derivatives in $U$. Using $\partial_Up=-\tfrac12$, it becomes
\begin{equation}
4ip\,\partial_U\chi=(\lambda+i)\chi ,
\end{equation}
whose solutions are $\chi=p^a$ with $a=-\tfrac12+\tfrac i2\lambda$. They are singular at $p=0$, and the two
ways of passing round the singularity, $(p\pm i0)^a$, give the two independent solutions.

Which combination is the in-mode follows from the known in-modes of the constant field, which are
parabolic-cylinder functions of positive frequency at
$T\to-\infty$~\cite{Nikishov:1970b,Gabriel:2000,Mahajan:2008}. In the symmetric gauge, in the form of
Ref.~\cite{Gabriel:2000}, they are
\begin{equation}
\phi_\sigma=D_a\big(e^{-3i\pi/4}\sqrt2\,(X+\sigma)\big)\,e^{-i\sigma T-iTX/2},\quad\sigma\in\mathbb R .
\label{eq:GSmode}
\end{equation}
Their behavior in the complex $U$ plane follows from the asymptotics of $D_a$. Write the argument as
$z=e^{-3i\pi/4}\sqrt2(X+\sigma)$; at fixed $V$, since $X=(V-U)/2$, it is linear in $U$,
\begin{equation}
z=\frac{e^{i\pi/4}}{\sqrt2}\,(U-V-2\sigma),
\end{equation}
and the phase $E\equiv e^{-iUV/4-i\sigma T-iTX/2}$ multiplying $D_a$ in the $U$-axial gauge is a Gaussian in
$U$. Both $D_a$ and $E$ are entire, so $e^{-iUV/4}\phi_\sigma=D_a(z)\,E$ is an entire function of $U$. For
large $|z|$ with $|{\rm ph}\,z|<3\pi/4$, $D_a(z)\simeq z^a e^{-z^2/4}$ (Eq.~12.9.1 of Ref.~\cite{DLMF}), and
the Gaussian $e^{-z^2/4}=e^{-i(U-V-2\sigma)^2/8}$ cancels $E$ exactly, both its $U^2$ and its linear terms, up
to a constant. Hence
\begin{equation}
e^{-iUV/4}\phi_\sigma\simeq{\rm const}\times z^a ,\quad |z^a|=|z|^{-1/2}e^{-(\lambda/2)\,{\rm ph}\,z} .
\end{equation}
In the lower half $U$ plane, ${\rm ph}\,z$ lies between $-3\pi/4$ and $\pi/4$, so this form holds throughout
and the mode decreases as $|U|^{-1/2}$. In the upper half plane, once ${\rm ph}\,U>\pi/2$, ${\rm ph}\,z$
exceeds $3\pi/4$, and $D_a$ acquires a second term proportional to $z^{-a-1}e^{+z^2/4}$ (Eq.~12.9.3 of
Ref.~\cite{DLMF}); with $E$ it gives $e^{iU^2/4}$ times linear terms, which grows as a Gaussian there. Its
Fourier components in $V$ inherit these properties, and each is a solution $e^{-ikV}(p\pm i0)^a$. Of the
two, only $(p+i0)^a$ is analytic in the lower half plane, since $(p-i0)^a$ has its branch point just below
the real $U$ axis. Every positive-frequency in-mode is therefore a superposition of the solutions
\begin{equation}
u_k=e^{-ikV}\,(k-U/2+i0)^a,\quad k\in\mathbb R .
\label{eq:uk}
\end{equation}
Explicitly, $e^{-iUV/4}\phi_\sigma=C\int\dd k\,e^{i(k-\sigma)^2}u_k$ with a constant $C$. Since $u_k$ is
analytic and bounded in the lower half plane (${\rm Re}\,a=-\tfrac12$), it is, by the argument of
Appendix~\ref{app:unruh}, of positive frequency in the affine parameter $U$ along every null line of
constant $V$.

The reflection $X\to-X$ exchanges $U$ and $V$ and maps the $U$-axial gauge to $eA=-\tfrac12V\dd U$;
combined with complex conjugation, which reverses the sign of the charge, it maps it to the $V$-axial gauge.
This $CP$ transformation maps solutions to solutions and in-modes to in-modes, and applied to $u_k$ gives
the negative-frequency in-modes,
\begin{equation}
w_k=e^{ikU}\,(k-V/2-i0)^{a^*},
\label{eq:wk}
\end{equation}
which are analytic and bounded in the upper half of the complex $V$ plane. Since $CP$ preserves the
modulus of the Klein--Gordon product, $u_k$ and $w_k$ have norms of equal magnitude and opposite sign. The
positive- and negative-frequency in-modes together span all solutions, and they lie in the spans of the
$u_k$ and of the $w_k$ respectively; the $u_k$ are therefore exactly the positive-frequency in-modes, and
the $w_k$ the negative-frequency ones. The
norms are also independent of $k$: a translation $U\to U+2c$, combined with a gauge transformation, maps
$u_k$ to $u_{k-c}$, and likewise for $w_k$. The common normalization therefore cancels in
Eq.~\eqref{eq:Nratio}.

In \RR\ we use the two solutions of Eq.~\eqref{eq:radial}
$x^{-1/2}M_{\kappa_W,\pm\mu}(ix/2)$, with $x=\rho^2$, which behave as $\rho^{\pm i\nu}$ at the horizon
(Appendix~\ref{app:whittaker}). Three combinations are needed, one for each surface on which we project;
each is fixed by what it does at the horizon or at infinity.
\begin{itemize}
\item The out-mode $u_{\rm out}=x^{-1/2}M_{\kappa_W,\mu}(ix/2)$ is the mode counted on
$\mathcal I^+_{\rm R}$. Nothing of it falls into $H^+$, so near the horizon it contains only the wave
$\rho^{+i\nu}$ emerging from $H^-$. The number of in-vacuum quanta in it is the flux~\eqref{eq:flat}. Let
$\mathcal A$ be the amplitude of $\rho^{-1-i\lambda+i\nu}e^{i\rho^2/4}$ in $u_{\rm out}$ at large $\rho$.
\item The mode $u_{\mathcal I}=x^{-1/2}M_{\kappa_W,-\mu}(ix/2)$ is the in-mode from $\mathcal I^-_{\rm R}$.
Nothing of it emerges from $H^-$, so near the horizon it contains only the wave $\rho^{-i\nu}$ falling into
$H^+$. Its in-vacuum content decides whether $\mathcal I^-_{\rm R}$ is empty.
\item The horizon mode is the in-mode from $H^-$, with nothing incoming from $\mathcal I^-_{\rm R}$. At
infinity it is purely outgoing, so it is the scattering solution of Appendix~\ref{app:whittaker}, and its
data on $H^-$ are $f_\nu=(-U)^{i\nu}$, Eq.~\eqref{eq:fhor}. Its in-vacuum content is $N_{H^-}$.
\end{itemize}

\paragraph*{Future null infinity.} On $\mathcal I^+_{\rm R}$ ($V\to\infty$, $U<0$), in the $V$-axial
gauge, $w_k\to e^{-i\pi a^*}(V/2)^{a^*}e^{ikU}$ and
$u_{\rm out}\to\mathcal A\,V^{-1/2-i\lambda/2}(-U)^{-1/2+iy}$, with $y=\nu-\lambda/2$. On a surface of large constant $V$, in the $V$-axial gauge, $D_U=\partial_U-iV/2$, and the
term of the product~\eqref{eq:KGV} that comes from the potential dominates; the product reduces to
$\int\dd U\,V\,w_k^*u_{\rm out}$, which is a Mellin integral:
\begin{equation}
|\langle w_k,u_{\rm out}\rangle|^2=2e^{-\pi\lambda}|\mathcal A|^2\,\frac{\pi}{\cosh\pi y}\,
\frac{e^{-\pi y\,{\rm sgn}\,k}}{|k|} .
\label{eq:wov}
\end{equation}
For the positive-frequency modes the same integral is dominated by the branch point of $u_k$ at $U=2k$,
which lies on $\mathcal I^+_{\rm R}$ only for $k<0$:
\begin{equation}
|\langle u_k,u_{\rm out}\rangle|^2=4\pi\big(1+e^{-\pi\lambda}\big)|\mathcal A|^2\,\frac{\Theta(-k)}{|k|} .
\label{eq:uov}
\end{equation}
Both integrals over $k$ carry the same factor $\int\dd k/|k|$, the $2\pi\delta(0)$ of boost frequency of
Eq.~\eqref{eq:deltanu}, and $y$ drops out when the two signs of $k$ in Eq.~\eqref{eq:wov} are added.
Equation~\eqref{eq:Nratio} then gives
\begin{equation}
\frac{N}{1+N}=\frac{\sum_k|\langle w_k,u_{\rm out}\rangle|^2}{\sum_k|\langle u_k,u_{\rm out}\rangle|^2}
=\frac{e^{-\pi\lambda}}{1+e^{-\pi\lambda}},
\end{equation}
so $N=e^{-\pi\lambda}$ for every $\nu$ which is Eq.~\eqref{eq:flat}.

On $\mathcal I^-_{\rm R}$ ($U\to-\infty$, $V>0$), in the $V$-axial gauge,
$u_{\mathcal I}$ behaves as $e^{iUV/2}$ times powers of $V$. The product $\langle w_k,u_{\mathcal I}\rangle$
is then a Fourier integral $\int\dd V\,e^{-i|U|V/2}(k-V/2+i0)^a(\dots)$, whose integrand is analytic and
decaying in the lower half of the complex $V$ plane. The only remaining point is the bifurcation point
$V=0$, where $u_{\mathcal I}$ carries no flux from $H^-$. The contour therefore closes, and
$\langle w_k,u_{\mathcal I}\rangle=0$ for all $k$. So $u_{\mathcal I}$ is a superposition of
positive-frequency in-modes, and its annihilation operator annihilates $|0,\mathrm{in}\rangle$:
$\mathcal I^-_{\rm R}$ is empty and uncorrelated with every other mode.

The populations on $H^-$ follow from the projection of Appendix~\ref{app:unruh}, with the plane waves
replaced by the in-modes. Since the three gauges coincide on $V=0$, the Klein--Gordon product is the one
used there, and the horizon mode has the same data $f_\nu=(-U)^{i\nu}$, Eq.~\eqref{eq:fhor}, and the same
norm as there, independent of the field. The negative-frequency in-modes~\eqref{eq:wk} reduce on $H^-$ to
plane waves,
\begin{equation}
\begin{split}
w_k\big|_{V=0}&=(k-i0)^{a^*}e^{ikU}=\sqrt{4\pi}\,c_k\,g_k,\\
|c_k|^2&=\begin{cases}1,&k>0,\\ e^{-\pi\lambda},&k<0,\end{cases}
\end{split}
\label{eq:whor}
\end{equation}
where $g_k=(4\pi|k|)^{-1/2}e^{ikU}$ are the normalized plane waves of Appendix~\ref{app:unruh}. The factor
$\sqrt{4\pi}$ is the normalization of the in-modes, $\langle w_k,w_{k'}\rangle=-4\pi\,\delta(k-k')$, the
same for all $k$ by the translation argument above; it drops out below. As a function of $k$, the factor
$(k-i0)^{a^*}$ has its branch point at $k=0$, and for $k<0$ it carries the phase $e^{-i\pi a^*}$, of modulus
$e^{-\pi\lambda/2}$.

In equation~\eqref{eq:whor} we see that on the past horizon the in-modes $w_k$ with $k>0$ are the
negative-frequency plane waves of Appendix~\ref{app:unruh}, while those with $k<0$ are its
positive-frequency plane waves, with weight $e^{-\pi\lambda}$. The mean number of in-vacuum quanta in the
unit-normalized horizon mode $\hat f_\nu$ is the sum of $|\langle\hat w_k,\hat f_\nu\rangle|^2$ over the
normalized negative-frequency in-modes $\hat w_k=w_k/\sqrt{4\pi}$. With the Bogoliubov coefficients of
Eq.~\eqref{eq:albe}, and $\int\dd k\,|\beta_{\nu k}|^2=n_B$, $\int\dd k\,|\alpha_{\nu k}|^2=1+n_B$ by
Eq.~\eqref{eq:deltanu}, this gives for $\nu>0$
\begin{equation}
\begin{split}
N_{H^-}&=\int_0^\infty\!\dd k\,|\beta_{\nu k}|^2+e^{-\pi\lambda}\int_{-\infty}^0\!\dd k\,|\alpha_{\nu k}|^2\\
&=n_B+e^{-\pi\lambda}(1+n_B).
\end{split}
\label{eq:Einstein}
\end{equation}
This has the form of Einstein's relations. The first term is the Unruh population. The second is emission
into the horizon mode by the Schwinger process, spontaneous with probability $A_{\rm s}=e^{-\pi\lambda}$, the
inertial number of pairs per mode, and stimulated by the bath with $B_{\rm s}\,n_B$, $B_{\rm s}=A_{\rm s}$, as for any boson.

For $\nu<0$ the horizon mode has negative norm; normalized to $-1$, its plane-wave weights of
Appendix~\ref{app:unruh} are $1+n_B$ for $k>0$ and $n_B$ for $k<0$, now with $n_B=n_B(|\nu|)$. The number
of antiparticles is its weight on the positive-frequency in-modes $u_k$. Completeness of the in-modes,
$\int\dd k\,\big(|\langle\hat u_k,\hat f_\nu\rangle|^2-|\langle\hat w_k,\hat f_\nu\rangle|^2\big)
=\langle\hat f_\nu,\hat f_\nu\rangle=-1$, gives it from Eq.~\eqref{eq:whor} alone:
\begin{equation}
\bar N_{H^-}=\big[1+n_B+e^{-\pi\lambda}n_B\big]-1=\big(1+e^{-\pi\lambda}\big)\,n_B .
\end{equation}
Here the Schwinger term multiplies $n_B$ alone, because for a mode of negative norm the bath's
positive-frequency weight is $n_B$ rather than $1+n_B$. These are Eqs.~\eqref{eq:NH}. The products with
$u_k$ can also be computed directly; on $H^-$ they are Beta functions, and they reproduce the weights used
here.

\end{document}